\documentclass[a4paper,12pt]{article}
\input{preamble}
\title{Stablecoins, Banks, and the Elasticity of Money}

\author{%
  Rhys Bidder%
  \thanksANote{CEPR (\textit{E-mail}: \url{rhys@rhysbidder.com}).}%
  \and %
  Maria Elena Filippin%
  \thanksANote{Central Bank of Ireland (\textit{E-mail}: \url{mariaelena.filippin@centralbank.ie}).}%
}

\date{December 30, 2026}

\newif\ifshowappendix
\showappendixtrue

\begin{document}

\hypersetup{pageanchor=false}
\newgeometry{top=0.95in, bottom=0.95in, left=22mm, right=22mm}
\maketitle
\thispagestyle{empty}
\vspace{0.5em}

\begin{abstract}
We study how stablecoins affect the elasticity of money and the role of bank balance sheets and backing assets. In a New Keynesian model, banks can issue deposits by lending, while stablecoin issuers must acquire backing assets. After a loss of bank capital, stablecoins replace more than a third of the payment liquidity lost from cash and payment deposits in our calibration. Yet total payment liquidity falls more than without stablecoins, as households shift toward savings deposits. When purchases require more payment liquidity, households increase payment liquidity by less with stablecoins, but the cost of payments rises less and consumption falls less. Stablecoins also weaken the impact of a monetary tightening on output and inflation. With a fixed stock of bonds outside the central bank and a fixed share held by other investors, issuers buy bonds from banks. At a common reserve rate, stablecoins lower the bond yield, but with total Treasury debt fixed relative to GDP, the government needs a larger primary surplus because it replaces cash and reserves with bonds. Welfare effects are modest and depend on the resource cost of managing stablecoins.
\vspace{0.5cm}
\blfootnote{The views expressed in this paper, and any errors or omissions, are those of the authors and do not necessarily reflect those of the Central Bank of Ireland, the Eurosystem, Chainlink Labs, BCP Technologies Ltd, Coinbase, or Coinbase Research Institute.
}
\end{abstract}
\clearpage
\restoregeometry
\setcounter{page}{1}
\hypersetup{pageanchor=true}

\section{Introduction}
An economy needs its supply of money to adjust when the demand for payment services changes. The Bank for International Settlements (\citeyear{BIS2025NextGeneration}) emphasizes the importance of an elastic supply of money for settling large-value payments on time. Bank deposits appear well suited to this task: a bank can make a loan and issue a deposit. A stablecoin issuer must acquire the assets permitted by its backing rule before it can issue more stablecoins. This contrast has led to a simple ranking in policy discussions: bank money is elastic, and fully backed money is not.

%%%%%%%%%%% Motivation
This ranking overlooks the balance sheets behind both forms of money. The backing requirement tells us why a stablecoin issuer cannot create money by lending. To infer from this that stablecoins cannot make the supply of money more elastic is to treat the issuer's balance sheet as if it were the whole monetary system. The ability of a bank to expand depends on its net worth, leverage, and lending opportunities. Bank money may be less elastic when bank intermediation is impaired. A stablecoin issuer depends instead on the availability, ownership, and price of eligible backing assets. Its supply can expand when banks release government bonds, when the government issues more debt, or when other investors sell. None of these sources is automatic.

%%%%%%%%%%% Main research question
We ask how stablecoins affect the elasticity of money, and how the answer depends on bank balance sheets and on the supply of backing assets. An issuer can expand when banks cut back. But how much liquidity households obtain also depends on which balances they give up and on the cost of making payments. We study both the loss of bank capital and an increase in the payment liquidity needed for a given purchase. We also study monetary transmission, bank balance sheets, the cost of government debt, volatility, and welfare. We ask how the results depend on remuneration and backing.

%%%%%%%%%%% Model
To address these questions, we build a New Keynesian model with banks and stablecoin issuers. Households hold cash, payment deposits, savings deposits, and stablecoins, which provide different liquidity services. Banks finance productive capital, reserves, and government bonds with deposits and net worth. Stablecoin issuers back their liabilities with bank payment deposits and government bonds. Bank lending is constrained by bank net worth, as in \textcite{Gertler2011}, and payment activity creates settlement costs for banks. Stablecoin issuance is constrained by the cost and availability of backing assets and by households' willingness to hold stablecoins. We compare an economy without stablecoins with economies in which stablecoins are either unremunerated or remunerated.

% Demand side
The model separates two margins that are often combined. A nested constant elasticity of substitution (CES) aggregator describes the substitutability and the liquidity contribution of cash, payment deposits, stablecoins, and savings deposits. A logit block describes competition among providers within each category. This separation allows us to change the substitutability of monetary assets without changing the parameters governing switching between providers. Effective pricing power can still change because households also substitute across products.\footnote{
Banks have market power in the deposit market even without stablecoins.}
Banks adjust deposit rates gradually, remunerated stablecoin issuers choose their rate each period, and unremunerated stablecoins pay a gross nominal return of one.

% Supply side
Government bonds are a key link between banks and stablecoin issuers. Issuers hold bonds as backing. With the stock of bonds outside the central bank fixed and other investors holding a fixed share, issuers buy bonds that banks release. If other investors' holdings respond to yields, they can also release bonds or absorb some of the bonds banks sell. When the government issues new debt, the additional bonds can be acquired by banks, issuers, or other investors. New debt supports stablecoin expansion only if issuers acquire it at the resulting prices and households demand the associated stablecoins. Banks, in turn, choose how much to lend and how to split their liquid assets between bonds and reserves. Lending is limited by the incentive constraint on bankers, while bonds and reserves differ in their returns and in how much they reduce settlement costs. Stablecoins affect this choice through two opposing channels. Issuers buy bonds that help banks settle payments, while stablecoins displace payment deposits and reduce the settlement traffic that banks must process. The balance between the two channels determines how bank portfolios and government bond rates respond to stablecoin entry.

% Measure findings
For the monetary system as a whole, we measure elasticity relative to a given shock, as the response of payment liquidity when each money is weighted by its marginal contribution, after prices, portfolios, and balance sheets have adjusted. We also report what it costs households to obtain that liquidity. Neither response alone identifies a supply curve. Households' willingness to substitute across monetary assets is not the same as issuers' ability to supply them. A stablecoin can be a close substitute for a payment deposit without being able to expand when the supply of deposits contracts. We distinguish the gross replacement provided by stablecoins from the net resilience of the monetary system, which requires total payment liquidity to fall by less than in the economy without stablecoins.

%%%%%%%%%%% Findings
Our results show why gross replacement need not imply net resilience. After an adverse capital-quality shock, stablecoins replace more than a third of the payment liquidity lost from cash and payment deposits in our calibration. Yet total payment liquidity falls further than it would without stablecoins. The loss from cash and payment deposits is larger. Households shift toward savings as the cost of savings services rises less than the cost of payments. The distinction matters for interpreting a rise in stablecoin balances when bank deposits contract.

When purchases require more payment liquidity, stablecoins supply about two fifths of the increase in payment liquidity on impact in the stablecoin economies. Households hold less additional payment liquidity than without stablecoins, yet its cost rises less and they cut consumption by less. At 1\% adoption the cost per unit of effective payment liquidity rises by 0.17\%, against 0.22\% without stablecoins. The result changes little when we first reduce bank net worth. Our quarterly model does not address intraday settlement.

The capital-quality results are similar with the stock of bonds outside the central bank fixed. Stablecoins replace 36--40\% of the loss from cash and payment deposits eight quarters after the shock. Total payment liquidity falls by 1.8--2.2\%, compared with 0.8\% without stablecoins. Other investors hold a fixed share of bonds in this experiment, so the issuers buy bonds from banks. When the government issues more debt, it matters who buys it. A bond acquired by a bank can help it settle payments, while a bond acquired by an issuer can back new stablecoins.

The backing mix also shapes how money responds to monetary policy, but interest-rate pass-through and monetary transmission are different objects. A remunerated stablecoin passes through much of the return on its backing portfolio. Deposit backing weakens this link: at matched adoption of 1\% of annual GDP, the impact pass-through of the reserve rate to the stablecoin rate falls from 0.90 with bond-only backing to 0.46 with 60\% deposit backing. Despite this pass-through, output and inflation fall less on impact after the same monetary-policy innovation in the stablecoin economies, and stablecoin entry narrows the local determinacy region of the policy rule.

Stablecoin entry affects bank balance sheets and the cost of government debt. Stablecoin competition reduces profit from deposit taking by about 9\%, even though total bank funding and productive intermediation change little. Stablecoin expansion can also reduce bank settlement traffic while removing bonds that supply settlement assets. The effect on government bond rates is an equilibrium outcome of bank portfolio choices and does not follow mechanically from greater bond demand. In a separate experiment with 1\% adoption and 30\% deposit backing, the government bond rate falls by about 3.5 basis points if the central bank accommodates lower reserve demand at an unchanged rate. With total Treasury debt fixed relative to GDP, the small interest saving is more than offset by lost revenue from cash. The required primary surplus rises. If the central bank instead keeps its balance sheet fixed relative to GDP, the government bond rate rises. We examine these alternatives in Section \ref{s:results:reserves}.

Output, consumption, and bank-net-worth variances fall, while inflation variance rises. The welfare effects are modest. At a common management charge, the gain is about 0.3\% of consumption if the charge returns to households in full. It becomes a small loss if the entire charge pays for resources.

% Implications
These findings do not establish that stablecoins are intrinsically more or less elastic than bank deposits. Banks and stablecoin issuers draw on different assets and face different constraints, and each can affect the other's ability to supply money. For policy, the results suggest assessing stablecoins by their net effect on payment liquidity, and evaluating backing rules together with their effects on bank funding, settlement assets, and monetary transmission.\\

\noindent
%%%%%%%%%%% Related Literature
\textbf{Related literature}. \hspace{0.5mm} Our paper contributes to the literature on the macroeconomic effects of stablecoins. Closest to our work, \textcite{Hofmann2026} study stablecoins in a quantitative model calibrated to the United States, with bank failures, bailout guarantees, and distortionary taxes. In their baseline, stablecoins are unremunerated and backed by Treasury bills. They identify a bank lending channel, through which stablecoins raise bank funding costs and reduce credit supply, and a fiscal space channel, through which issuers' demand for Treasury bills lowers sovereign borrowing costs. Their model also accounts for the seigniorage lost when households give up cash, but the fall in Treasury-bill yields dominates, in line with the demand elasticities estimated by \textcite{Eren2026}. In our model the bond rate also falls, mainly because banks process fewer payments relative to their settlement assets. With total Treasury debt fixed relative to GDP, private investors hold more of the same debt, and the lost seigniorage outweighs the interest saving. \textcite{Hofmann2026} also find that stablecoins amplify the real effects of monetary policy, because deposit rates respond more strongly to the policy rate. In our model, by contrast, output and inflation respond less to a monetary tightening in the stablecoin economies, and deposit-rate pass-through changes little. \textcite{Coste2024}, \textcite{Ferrari2026}, and \textcite{Altavilla2026} examine the balance-sheet and safe-asset channels of stablecoins. \textcite{Benigno2026} follow a stablecoin issue through sectoral balance sheets under US, EU, and UK rules. They show that the backing requirement determines whose balance sheet absorbs stablecoin growth, and that the public sector loses seigniorage only on the part of demand that replaces banknotes. We study these questions in general equilibrium, where bond yields, bank portfolios, and cash holdings adjust. Our contribution is to trace where issuer backing comes from, how banks, issuers, and other investors share government bonds, and how these allocations affect the ability of the monetary system to supply payment liquidity when bank intermediation is impaired. We compare unremunerated and remunerated stablecoins and, unlike \textcite{Hofmann2026}, abstract from bank failures.

A related literature studies central bank digital currencies (CBDCs) that compete with bank deposits. \textcite{Chiu2023} and \textcite{Paul2025} study CBDC as an outside option to bank deposits and its interaction with bank market power, and \textcite{Chen2025} study how CBDC affects the transmission of preference shocks and welfare under different banking structures. Work on CBDC and bank funding, including \textcite{Burlon2024}, \textcite{Abad2025}, \textcite{Niepelt2024}, and \textcite{Chen2024}, studies deposit displacement, collateral, bank constraints, settlement assets, and the operational framework of monetary policy. \textcite{Bidder2025} combine the substitution of CBDC for deposits in normal times with endogenous systemic withdrawals. Stablecoins differ from CBDC because a private issuer must acquire backing assets, which links household demand to bank funding and to the market for public debt.

Our analysis builds on monetary models in which household liquidity services and intermediary settlement services create distinct safe rates. \textcite{Lenel2019} and \textcite{Piazzesi2022} show how these services separate observed returns from the return implied by the household stochastic discount factor. \textcite{Haddad2021} emphasize that assets held through intermediaries are priced through intermediary balance sheets. We place stablecoin backing inside this structure. Government bonds support both bank settlement and stablecoin issuance, so their allocation matters alongside their aggregate supply. This relates to \textcite{Angeletos2023}, for whom public debt itself supplies private liquidity. In our model, government bonds matter because they can back a private liability that provides payment services to households. The deposits channel in \textcite{Drechsler2017} and \textcite{Drechsler2021} links deposit franchise values and funding costs to monetary transmission.

Our model draws on \textcite{Gertler2011} for the incentive constraint on bankers and on \textcite{Gerali2010} for retail rate setting and gradual rate adjustment. Provider choice within a deposit category draws on the discrete-choice demand models of \textcite{Mcfadden1974}, \textcite{Anderson1992}, and \textcite{Berry1994}, and on their application to bank deposits by \textcite{Dick2008} and \textcite{Egan2017}. Substitution across cash, deposits, and stablecoins is instead governed by the household's liquidity-services technology.\\

% Roadmap
The rest of the paper is organized as follows. Section \ref{s:model} presents the model. Section \ref{s:elasticity} defines our measures of the elasticity of money and the role of stablecoin backing. Section \ref{s:calibration} describes the calibration, and Section \ref{s:results} presents the quantitative results. Section \ref{s:conclusion} concludes.

\section{New Keynesian model with stablecoins and deposits}\label{s:model}
\begin{figure}[ht]
    \centering
    \caption{Balance-sheet structure of the model economy}
    \smallskip
    \includegraphics[width=\textwidth]{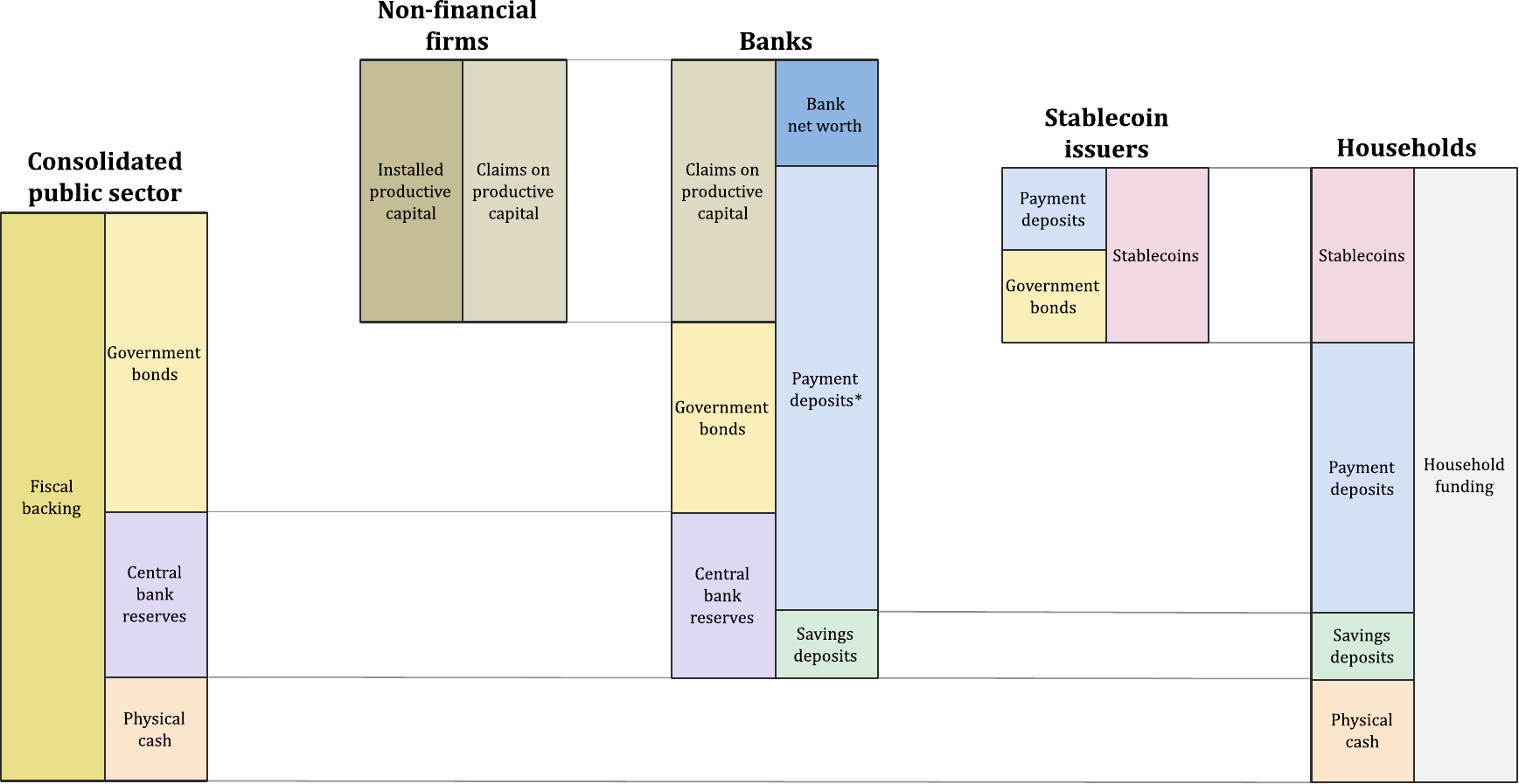}
    \vskip 1em
    \begin{minipage}{\textwidth}
        \footnotesize
        \textit{Note}: Government bonds are also held by other investors not shown in the figure. Banks own the capital and rent it to firms. The entries for firms show the capital they rent. Firms hold payment deposits to pre-fund a fraction of the wage bill; these are omitted from the stylized firm balance sheet for simplicity. * Banks' payment deposits include firm and issuer balances.
    \end{minipage}
    \label{fig:bs}
\end{figure}

We introduce stablecoins and two types of bank deposits into a New Keynesian model. Households hold cash, payment deposits, savings deposits, and stablecoins, which provide different liquidity services. Banks fund investments in productive capital, government bonds, and reserves using deposits and net worth. A Gertler--Karadi financial friction links their lending capacity to net worth, while liquid assets reduce the settlement costs associated with payment-active deposits. Stablecoin issuers back their liabilities with payment deposits and government bonds, subject to a minimum deposit-backing requirement. We consider both unremunerated and remunerated stablecoins, and compare them with an economy without stablecoins. Banks and remunerated stablecoin issuers set returns taking account of households' substitution across providers and monetary assets. Other investors hold a fixed share of government bonds. Firms produce goods using capital and labor, with nominal rigidities from retail price setting. They hold payment deposits to pre-fund a fraction of their wage bill. In an ample-reserve system, the central bank sets the return on reserves, while reserve quantities follow a separate rule. Fiscal policy adjusts taxes and spending in response to public debt and output, allowing the supply of government bonds available for stablecoin backing to vary over time. Figure \ref{fig:bs} summarizes the main balance-sheet positions and financial links across sectors. A bar denotes a steady-state value unless otherwise specified.

%%%%%%%%%%%%%%%%%%%%%% HHs
\subsection{Households} \label{hhs}
The economy is populated by a continuum of identical and infinitely lived households of unit mass. We assume that money-like assets provide liquidity services supporting consumption through a cash-in-advance (CIA) constraint. Households hold cash, $m^c_{t+1}$, payment deposits, $D^P_{t+1}$, savings deposits, $D^T_{t+1}$, and stablecoins, $s_{t+1}$. These balances are chosen at date $t$ and expressed in units of the date-$t$ consumption good. They provide liquidity services for consumption at date $t$ and are carried into date $t+1$, when their financial payoffs are received.

Liquidity services are produced by a nested constant elasticity of substitution (CES) structure. For each nest $j\in\{D,C,L\}$, $\eta^j>0$ is the elasticity of substitution between its two inputs, and $\mu^j\in(0,1)$ measures the relative preference for its first input.\footnote{
We use the Cobb-Douglas limit at $\eta^j=1$ only for a two-input nest with weights summing to one. We take $\eta^D>1$ throughout.
}
At the lowest level, payment deposits and stablecoins are combined into a digital-money aggregate,\footnote{
In the economy without stablecoins, the stablecoin input is removed from this nest while keeping the weight $\mu^D$ unchanged, so that
\[
M^{dig}_{t+1}=(\mu^D)^{\frac{\eta^D}{\eta^D-1}}a_PD^P_{t+1},
\]
for $\eta^D\neq1$, and the household does not choose stablecoin balances. When $\eta^D>1$, this expression coincides with the digital-money aggregate evaluated at $s_{t+1}=0$. Since the liquidity-service parameters are the same in all economies, deposits provide the same services in each, and differences across economies reflect only stablecoin entry.
}
\begin{equation}
    M^{dig}_{t+1} = \left[ \mu^D(a_P D^P_{t+1})^{\frac{\eta^D-1}{\eta^D}} +\vartheta_s s_{t+1}^{\frac{\eta^D-1}{\eta^D}} \right]^{\frac{\eta^D}{\eta^D-1}}. \label{dmagg}
\end{equation}
Cash and digital money are then combined into payment liquidity,
\begin{equation}
    L^{pay}_{t+1} = \left[ \mu^C(m^c_{t+1})^{\frac{\eta^C-1}{\eta^C}} +(1-\mu^C)(M^{dig}_{t+1})^{\frac{\eta^C-1}{\eta^C}} \right]^{\frac{\eta^C}{\eta^C-1}}. \label{payliqagg}
\end{equation}
Lastly, payment liquidity and savings deposits provide the liquidity services required to finance consumption:
\begin{equation}
    \mathcal{C}^L_{t+1} \equiv \left[ \mu^L(L^{pay}_{t+1})^{\frac{\eta^L-1}{\eta^L}} +(1-\mu^L)(a_T D^T_{t+1})^{\frac{\eta^L-1}{\eta^L}}\right]^{\frac{\eta^L}{\eta^L-1}}. \label{liqserv}
\end{equation}
The weight $\vartheta_s$ measures how useful stablecoins are for payments. In the baseline $\vartheta_s=1-\mu^D$. We vary $\vartheta_s$ independently of $\mu^D$ in Section~\ref{sec:adoption}. The parameters $a_P>0$ and $a_T>0$ convert payment and savings deposit balances into service units, respectively. These conversions do not create additional balances.\footnote{
The conversion factors preserve the broad service index at reference balances from a benchmark in which banks offer a single deposit combining payment and savings services. They are not separately estimated payment-productivity coefficients. The parameter $a_P$ also determines the settlement traffic generated by household payment deposits, as described in the banking block.
}
Payment deposits and stablecoins provide digital payment services. Savings deposits do not directly settle purchases, but their ready conversion into payment balances and linked-account services provide convenience, which explains their inclusion in the broader liquidity aggregate. Both deposit categories provide bank funding, while household payment deposits also generate settlement traffic.

The household derives utility from consumption, $c_t$, and disutility from labor supplied to firms, $l_t$, according to $U(c_t)-V(l_t)$. Consumption is subject to the CIA constraint $c_t \leq \mathcal{C}^L_{t+1}$. We focus on an interior equilibrium in which this constraint binds:
\begin{equation}
    \mathcal{C}^{L}_{t+1}=c_t. \label{bindingcia}
\end{equation}

Cash pays no nominal interest. We assume returns on payment deposits, savings deposits, and stablecoins are nominally riskless, so the interest paid from $t$ to $t+1$ is known at $t$. The household's period real budget constraint is
\begin{align}
    c_t + m^c_{t+1} + D^P_{t+1} + D^T_{t+1} + (1+\tau^{cat}_t)s_{t+1} &= d_t + (1-\tau^N_t) w_t l_t \nonumber\\
    & \hspace{0.5cm} + \frac{m^c_t + R^P_t D^P_t + R^T_t D^T_t + R^s_t s_t}{\pi_t},\label{hhbc}
\end{align}
where $d_t$ denotes total distributions and transfers received by households, including distributed income from banks, firms, and stablecoin issuers, the net cash flow from other investors, and the part of the management charge returned to households. The real wage is $w_t$, and $\tau^N_t$ is the labor income tax rate. $R^P_t$, $R^T_t$, and $R^s_t$ are the nominal gross returns on payment deposits, savings deposits, and stablecoins, respectively, while $\pi_t=p_t/p_{t-1}$ is gross inflation. The term $\tau^{cat}_t$ is a common per-period charge per unit of stablecoin balances, capturing in reduced form the burden of accessing and managing stablecoin balances. We interpret it as the costs, beyond those of a bank account, of onboarding, conversion, account management, and a secure wallet, as well as the more elaborate custody and security arrangements that may be needed for larger positions. We refer to it as the management charge. It is distinct from the CES weights, which determine the services a balance provides. The issuer does not receive this charge. A fraction $\zeta\in[0,1]$ pays for resources and the remainder returns to households as distributed profits. Each household takes the distribution as given, so it faces the full charge on each additional unit held.

The household maximizes expected lifetime utility
\begin{equation}
    \mathbb{E}_0 \sum^\infty_{t=0} \beta^t \left[\frac{c_t^{1-\gamma}-1}{1-\gamma}-\varphi_l\frac{l_t^{1+1/\phi_l}}{1+1/\phi_l} \right], \label{objfunch}
\end{equation}
by choosing consumption, hours worked, cash, payment deposits, savings deposits, and stablecoins, subject to equations (\ref{dmagg})--(\ref{hhbc}). In equation (\ref{objfunch}), $\beta\in(0,1)$ is the discount factor, $\gamma>0$ governs the curvature of consumption utility, $\varphi_l>0$ scales labor disutility, and $\phi_l>0$ is the Frisch elasticity of labor supply. When $\gamma=1$, consumption utility is defined by its logarithmic limit, $\log c_t$. This is the specification used in the quantitative analysis.

Let $\lambda^{BC}_t$ denote the multiplier on the budget constraint and $\lambda^{CIA}_t$ the multiplier on the CIA constraint. Define the household real stochastic discount factor as
\begin{equation}
    \Lambda_{t,t+1}\equiv \beta\frac{\lambda^{BC}_{t+1}}{\lambda^{BC}_t},
\label{hhsdf}
\end{equation}
and the current goods value of a unit nominal payoff next period as
\begin{equation}
    P^N_t \equiv \mathbb{E}_t \left[ \Lambda_{t,t+1} \frac{1}{\pi_{t+1}}\right] = \frac{1}{R^e_{t+1}}, \label{nompayoff}
\end{equation}
where $R^e_{t+1}$ is the household's shadow nominal required return on a hypothetical nominally riskless claim providing no liquidity services. It is implied by the household's stochastic discount factor and need not coincide with the return on government bonds or reserves, which households do not hold directly.

The household optimality conditions are derived in Appendix \ref{app:hhs}. Since nominal returns are known at $t$, the asset Euler equations imply the following user costs of the monetary assets:
\begin{align}
    p^c_t &\equiv 1 - P^N_t, \label{usercostmc} \\
    p^P_t &\equiv 1 - R^P_{t+1} P^N_t, \label{usercostdp} \\
    p^T_t &\equiv 1 - R^T_{t+1} P^N_t, \label{usercostdt} \\
    p^s_t &\equiv 1 + \tau^{cat}_t - R^s_{t+1} P^N_t \label{usercosts},
\end{align}
where user costs measure the current cost of holding each monetary asset net of the discounted value of its future financial payoff.

Rate pass-through and user-cost pass-through are distinct. Totally differentiating equation (\ref{usercosts}) gives
\begin{equation}
    \mathrm{d}p^s_t = \mathrm{d}\tau^{cat}_t + \frac{R^s_{t+1}}{R^e_{t+1}} \left(\mathrm{d}\log R^e_{t+1}-\mathrm{d}\log R^s_{t+1} \right). \label{stablecoinusercostchange}
\end{equation}
For a given management charge, a higher shadow required return raises the user cost of stablecoins, while a higher promised stablecoin return reduces it. With an unremunerated stablecoin, $R^s_{t+1}=1$, so its paid rate does not respond to monetary policy. Its user cost and equilibrium quantity can nevertheless change through the household's valuation of future nominal payoffs.

Conditional on consumption purchases, the household chooses the least-cost composition of monetary assets that provides the required liquidity services. Let $e_t(\mathbf{p}_t,c_t)$ be the minimum user-cost expenditure needed to provide these services, where $\mathbf{p}_t = (p^c_t, p^P_t, p^T_t, p^s_t)'$. Let $\upsilon_t$ denote the multiplier on the liquidity-services constraint in the household expenditure minimization problem.\footnote{
See Appendix \ref{app:hhs} for the derivation}
Since the CES liquidity-services technology is homogeneous of degree one, minimum expenditure is linear in the required quantity of services. The unit cost of broad liquidity services, $P^L_t$, satisfies
\begin{equation}
    P^L_t \equiv e_t(\mathbf{p}_t,1) = \upsilon_t =\frac{\lambda^{CIA}_t}{\lambda^{BC}_t}. \label{liquidityunitcost}
\end{equation}
The corresponding unit cost of payment liquidity is
\begin{equation}
    P^{pay}_t = P^L_t \mu^L \left(\frac{L^{pay}_{t+1}}{\mathcal{C}^L_{t+1}}\right)^{-1/\eta^L}. \label{paymentunitcost}
\end{equation}
Thus, $P^{pay}_t$ measures the household's unit cost of obtaining payment liquidity, while $P^L_t$ also incorporates the services provided by savings deposits. Both indices are expressed in units of the consumption good. The household's consumption and labor-supply conditions can be written as
\begin{align}
    c_t^{-\gamma} &= \lambda^{BC}_t(1+P^L_t), \\
    \varphi_l l_t^{1/\phi_l}c_t^\gamma &= \frac{(1-\tau^N_t)w_t}{1+P^L_t}. \label{liquiditywedge}
\end{align}
The cost of liquidity services enters household decisions as a wedge. Stablecoins can limit an increase in this cost when bank payment services contract. An increase in stablecoin balances alone does not establish that payment conditions have improved: this also depends on the services displaced and the resulting cost of obtaining liquidity.

The liquidity-service cost also affects the household's valuation of future nominal payoffs. Substituting $\lambda^{BC}_t=c_t^{-\gamma}/(1+P^L_t)$ into equation (\ref{nompayoff}) gives
\begin{equation}
    P^N_t = \beta\mathbb{E}_t\left[\left(\frac{c_{t+1}}{c_t}\right)^{-\gamma}\frac{1+P^L_t}{1+P^L_{t+1}}\frac{1}{\pi_{t+1}}\right].\label{nompayoffdecomposition}
\end{equation}
Under certainty, the shadow required return satisfies
\begin{equation}
    \log R^e_{t+1}=-\log\beta+\gamma\log\left(\frac{c_{t+1}}{c_t}\right)+\log\pi_{t+1}+\log\left(\frac{1+P^L_{t+1}}{1+P^L_t}\right). \label{shadowreturncertainty}
\end{equation}
Greater patience lowers the required return. Faster consumption growth and higher inflation raise it, holding the other components fixed. A higher future liquidity-service cost relative to the current cost also raises the required return, because consumption requires both goods and the liquidity services supporting their purchase. Under uncertainty, valuation is governed by equation (\ref{nompayoffdecomposition}), which accounts for the joint variation in consumption growth, liquidity costs, and inflation.

%%%%%
\paragraph{Conditional provider choice.} \label{condprovchoice} For a given quantity of each monetary asset, the household allocates its balances across providers.\footnote{
We introduce provider-specific tastes as a conditional allocation assumption within each product category. Substitution across categories remains governed by the nested liquidity-services aggregator.
}
For each product category $x\in\{P,T,s\}$, provider $j$'s financial user cost is $u^x_{j,t}\equiv1-R^x_{j,t+1}P^N_t=(R^e_{t+1}-R^x_{j,t+1})/R^e_{t+1}$. For stablecoins, the full user cost is $\tau^{cat}_t + u^s_{j,t}$. Since the management charge is common across issuers, it affects the demand for stablecoins relative to other monetary assets, but leaves conditional provider shares unchanged at given quoted rates.

Following the conditional-logit framework of \textcite{Mcfadden1974} and \textcite{Train2009}, we assume a logit allocation across providers. Let $\alpha_x>0$ govern responsiveness to provider user costs, and let $\varpi^x_j>0$, with $\sum_j\varpi^x_j=1$, measure household attachment to provider $j$. We impose symmetry across providers within each product category when evaluating equilibrium conditions. Provider $j$'s share of the total quantity of product $x$, denoted $\sigma^x_{j,t}$, is
\begin{equation}
    \sigma^x_{j,t} = \frac{\varpi^x_j\exp(-\alpha_xu^x_{j,t})}{\sum_h\varpi^x_h\exp(-\alpha_xu^x_{h,t})}. \label{providershare}
\end{equation}
Holding the household's payoff valuation $P^N_t$ and competing providers' rates fixed, the own-rate semi-elasticity of provider $j$'s share is
\begin{equation}
    \frac{\partial \log \sigma^x_{j,t}}{\partial R^x_{j,t+1}}=\frac{\alpha_x(1-\sigma^x_{j,t})}{R^e_{t+1}}. \label{providershareelasticity}
\end{equation}
Equation (\ref{providershareelasticity}) represents the within-category switching margin, or, in other words, how provider $j$'s share changes when it changes its quoted rate, holding the total quantity of product $x$ fixed. A higher rate attracts balances from other providers of the same monetary asset.

Let $\bar{u}^x_t$ denote the minimized user cost of category $x$, before any stablecoin management charge and accounting for provider attachment. Its expression is derived in Appendix \ref{app:hhs}. After the allocation across providers, the user costs entering the household's category-allocation problem are
\[
    p^P_t = \bar{u}^P_t, \qquad p^T_t = \bar{u}^T_t, \qquad p^s_t = \tau^{cat}_t + \bar{u}^s_t.
\]
When providers in a category offer the same rate, $\bar{u}^x_t = 1-R^x_{t+1}P^N_t$, so these expressions coincide with the user costs defined above. A change in provider $j$'s rate affects the category user cost according to
\begin{equation}
    \frac{\partial p^x_t}{\partial R^x_{j,t+1}} = -\sigma^x_{j,t} P^N_t =- \frac{\sigma^x_{j,t}}{R^e_{t+1}}. \label{providerratecategorycost}
\end{equation}
Therefore, a higher rate has two effects: it attracts balances from competing providers and lowers the category user cost, potentially increasing total demand for the monetary asset.

When setting their rates, banks and remunerated stablecoin issuers take consumption purchases, the household's payoff valuation, backing-asset prices, and competitors' rates as given. They internalize the effects of their own rate on their provider share and on product-category total demand. Consumption and aggregate financial conditions remain endogenous in equilibrium.

%%%%%
\paragraph{Category substitution.} \label{catsubst} The conditional provider choice determines substitution across providers within a given product category. We now derive substitution across monetary-product categories, conditional on consumption purchases. Let $\mathbf{x}_{t+1}\equiv (m^c_{t+1},D^P_{t+1},D^T_{t+1},s_{t+1})'$ denote the vector of monetary balances. Define the compensated category-demand responses as
\begin{equation}
    t_{kj,t} \equiv \left. \frac{\partial x_{k,t+1}}{\partial p^j_t} \right|_{\mathcal{C}^L_{t+1}=c_t}, \qquad k,j\in\{c,P,T,s\}. \label{compensateddemand}
\end{equation}
These derivatives capture substitution across monetary-product categories following a change in their user costs, holding the liquidity services required to support consumption fixed.\footnote{Expenditure on liquidity services is allowed to adjust, while the level of liquidity services required to support consumption is held fixed.} See Appendix \ref{app:hhs} for the derivation.

%%%%%%%%%%%%%%%%%%%%%% Stablecoin issuer
\subsection{Stablecoin issuers} \label{scissuer}
Stablecoin issuers invest in government bonds, $b^s_{t+1}$, and payment deposits, $n^s_{t+1}$, and fund themselves using stablecoins, $s_{t+1}$.\footnote{
In the economy without stablecoins, the issuer block is absent, and $s_{t+1}$, $n^s_{t+1}$, $b^s_{t+1}$, and issuer costs are set to zero in all the conditions that follow.
} The balance sheet of a stablecoin issuer is, in real terms:
\begin{equation}
    b^s_{t+1}  +n^s_{t+1} = s_{t+1}. \label{scbs}
\end{equation}
Following the rules of the EU Markets in Crypto-Assets Regulation (MiCA) for e-money tokens, we assume that issuers must hold at least a fraction $\lambda^s$ of their backing as bank deposits:
\begin{equation}
    n^s_{t+1} \geq \lambda^s s_{t+1}, \label{db}
\end{equation}
where $\lambda^s\in[0,1)$ is the minimum deposit share. The 60\% case reflects the minimum for significant e-money tokens under MiCA, and we also examine lower positive shares. Bond-only backing is a separate corner with $n^s_{t+1}=0$. Having no positive floor does not by itself make an all-bond portfolio optimal.

To capture the costs associated with stablecoin issuance and redemption, we assume that payment deposits are fully available to meet redemption, while government bonds provide redemption liquidity with weight $\omega_s \in (0,1)$. The issuer incurs the real operating and redemption cost:
\begin{equation}
    C^s_t = \phi_s s_{t+1}^{\psi_s} \left(n^s_{t+1} + \omega_s b^s_{t+1} \right)^{1-\psi_s} \label{scicost}
\end{equation}
where $\phi_s > 0$ and $\psi_s>1$. Holding backing assets fixed, the cost increases with stablecoin issuance; holding issuance fixed, it decreases with the amount of backing assets available for redemption. When $\omega_s <1$, deposits are more effective than bonds in providing redemption liquidity. Therefore, deposits play for stablecoin issuers a role analogous to that of reserves for banks.

We focus on positive stablecoin issuance. In the mixed-backing cases, government bonds and payment deposits are both held. Government bonds yield the nominal gross return $R^b_{t+1}$ on bonds chosen at $t$. Conditional on stablecoin issuance, $s_{t+1}$, and the promised stablecoin returns, $R^s_{t+1}$, the stablecoin issuer maximizes the discounted payoff from its backing portfolio net of operating and redemption costs
\begin{equation}
    \mathbb{E}_t\left[ \Lambda_{t,t+1}\frac{R^b_{t+1}b^s_{t+1}+R^P_{t+1}n^s_{t+1}-R^s_{t+1}s_{t+1}}{\pi_{t+1}}\right]-C^s_t, \label{scportfolioobj}
\end{equation}
by choosing government bonds and payment deposits, subject to its balance sheet, equation (\ref{scbs}), and the backing requirement, equation (\ref{db}).

Let $\xi^s_t\geq0$ be the multiplier on the backing requirement. The backing-portfolio optimality conditions, derived in Appendix \ref{app:scissuer}, imply
\begin{equation}
    \mathbb{E}_t\left[ \Lambda_{t,t+1}\frac{R^P_{t+1}-R^b_{t+1}}{\pi_{t+1}}\right]+(1-\omega_s)(\psi_s-1)\frac{C^s_t}{n^s_{t+1}+\omega_s b^s_{t+1}}+\xi^s_t=0. \label{scportfolio}
\end{equation}
The first term captures the relative financial return on the two backing assets, while the second captures the additional redemption liquidity provided by deposits relative to government bonds. The multiplier $\xi^s_t$ is the shadow value of the minimum deposit-backing requirement.

In the reported mixed-backing cases the minimum binds, so that $n^s_{t+1}=\lambda^s s_{t+1}$. In the bond-only case, the analogous test at $n^s_{t+1}=0$ is one-sided.\footnote{
At the mixed-portfolio floor, the multiplier $\xi^s_t$ is non-negative. At the bond-only corner the marginal interest and redemption benefits from shifting toward deposits must not exceed the interest forgone on bonds. The steady-state calculations check these signs.}
Using the backing-portfolio first-order conditions, define the nominal gross marginal value of an additional unit of stablecoin issuance as
\begin{equation}
    MV^s_t \equiv (1-\lambda^s)R^b_{t+1}+\lambda^s R^P_{t+1}-R^e_{t+1}\phi_s\left[\lambda^s+\omega_s(1-\lambda^s)\right]^{1-\psi_s}. \label{scmv}
\end{equation}
A higher deposit-backing share affects the marginal value of issuance both through the return on the backing portfolio and through the amount of redemption liquidity available to the issuer.

We consider both unremunerated and remunerated stablecoins. In the unremunerated regime, the return is fixed at $R^s_{t+1} =1$, and issuers accommodate household demand provided that issuance is profitable. Since backing costs are proportional to issuance in the binding branch, the participation condition is $MV^s_t \geq 1$. We restrict attention to equilibria satisfying this condition.

In the remunerated regime, each issuer $j$ chooses the return on its stablecoin. Its balances are $s_{j,t+1}=\sigma^s_{j,t}s_{t+1}$. Taking the marginal value, aggregate financial conditions, and the rates offered by competing issuers as given, each issuer maximizes expected discounted profits from stablecoin issuance. The objective and first-order condition are given in Appendix \ref{app:scissuer}.

A change in an issuer's rate affects its stablecoin balances through two margins. First, households switch across stablecoin issuers according to the within-category switching condition (\ref{providershareelasticity}). Second, the resulting change in the stablecoin category user cost changes total stablecoin demand according to the compensated demand response, equation (\ref{compensateddemand}). The common management charge in equation (\ref{usercosts}) affects total stablecoin demand but, being common across issuers, does not affect the allocation of stablecoins across providers.

In the symmetric equilibrium across issuers, combining the issuer's first-order condition with equations (\ref{providershareelasticity}), (\ref{providerratecategorycost}), and (\ref{compensateddemand}), the optimal stablecoin rate can be rewritten as
\begin{equation}
    R^s_{t+1} = MV^s_t-\frac{R^e_{t+1}}{\alpha_s(1-\sigma^s_t)-\sigma^s_t t_{ss,t}/s_{t+1}}. \label{optrs}
\end{equation}
The stablecoin rate is equal to the marginal value of issuance minus a markdown reflecting the issuer's market power. Greater switching across issuers or a stronger response of aggregate stablecoin demand reduces the markdown of the stablecoin rate below its marginal value.

Remunerated issuers can adjust their rates without adjustment costs. This flexibility need not imply one-for-one pass-through from the policy rate, because backing returns, household payoff valuation, and demand responsiveness can all change.

%%%%%%%%%%%%%%%%%%%%%% Banks
\subsection{Banks} \label{banks}
The banking sector is organized in two layers, following the separation between retail banking and an internal bank treasury in \textcite{Gerali2010}. Retail branches set the rates on payment and savings deposits, while the bank treasury values the funding raised by the retail branches and chooses the bank's asset portfolio.

%%%%%
\subsubsection{Bank treasury} \label{banktreasury}
The bank treasury invests in productive capital, $k_{t+1}$, at unit price $q_t$; reserves, $r_{t+1}$; and government bonds, $b^b_{t+1}$; and funds these positions using bank net worth, $N_t$, and deposits. Total deposit funding is
\begin{equation}
    D_{t+1} = D^P_{t+1}+n^s_{t+1}+n^f_{t+1}+D^T_{t+1}, \label{totbankdep}
\end{equation}
where $n^s_{t+1}$ and $n^f_{t+1}$ are deposits held by stablecoin issuers and firms, respectively.

We use a modified version of the liquidity-management cost in \textcite{Niepelt2024} and \textcite{Chen2025}, and assume the bank treasury incurs a settlement cost that depends on payment activity and its holdings of liquid assets. Define settlement traffic and settlement assets, respectively, as
\begin{align}
    T^b_t &\equiv a_P D^P_{t+1}+n^s_{t+1}+n^f_{t+1}, \label{banktraffic}\\
    H^b_t &\equiv r_{t+1}+\omega_m b^b_{t+1}, \label{banksettlementassets}
\end{align}
where reserves are fully usable for settlement, while government bonds provide settlement liquidity through sale or repo in private markets, with weight $\omega_m \in (0,1)$.\footnote{
Savings deposits do not enter settlement traffic since they do not provide direct payment services.
} The real settlement cost is
\begin{equation}
    C^b_t = \phi_b\left(T^b_t\right)^\varphi\left(H^b_t\right)^{1-\varphi}, \label{bankcost}
\end{equation}
where $\phi_b>0$ is the scale of settlement costs and $\varphi >1$ is the elasticity of settlement costs with respect to settlement traffic. The settlement cost increases with payment activity and decreases with the bank's holdings of liquid assets.

The bank's balance sheet is, in real terms:
\begin{equation}
    q_t k_{t+1} + r_{t+1} +b^b_{t+1}+C^b_{t} = N_t + D_{t+1}. \label{bankbs}
\end{equation}
Settlement costs are paid at date $t$, so deposits and net worth must finance both asset holdings and current settlement costs. Let $R^F_{t+1}$ denote the gross return at which the bank treasury values the deposit funding raised by the retail branches. This is an internal transfer rate and does not correspond to an externally traded bank liability. This is the average transfer rate in the bank's accounts. For pricing, branches receive a separate credit for each type of balance, reflecting its marginal funding value. These credits sum to the same total in equilibrium. Retail branches distribute their profits to households, and bank net worth excludes them. Opening bank net worth before banker turnover is
\begin{equation}
    \mathcal{N}_t = \left[(1-\tau^K_t)q_{t-1}R^k_t+(q_t-\delta)\xi^q_t\right]k_t+\frac{R^r_t r_t+R^b_t b^b_t-R^F_t D_t}{\pi_t},
    \label{bankw}
\end{equation}
where $\tau^K_t$ is the capital-income tax rate, $R^k_t$ is the rental return on capital, $\xi^q_t$ is the capital-quality shock, $R^r_t$ is the nominal gross return on reserves, and $\delta \in (0,1)$ is the depreciation rate of capital.

Following \textcite{Gertler2011}, a fraction $\theta_t$ of bankers survives into period $t$, while new bankers enter with initial net worth proportional to the value of the existing capital stock. Bank net worth evolves according to
\begin{equation}
    N_t = \theta_t\mathcal{N}_t+\omega_{\mathrm{entry}}q_tk_t, \label{banknetworth}
\end{equation}
where $\theta_t \in (0,1)$ is the banker survival rate and $\omega_{\mathrm{entry}}>0$ governs the initial net worth of entering bankers. Households receive the net worth of exiting bankers and finance the initial net worth of entrants.

The bank treasury maximizes the continuation value of the bank which, evaluated at the optimal portfolio, satisfies
\begin{equation}
    V_t(N_t) = \mathbb{E}_t\left\{\Lambda_{t,t+1} \left[(1-\theta_{t+1})\mathcal{N}_{t+1}+\theta_{t+1}V_{t+1}(\mathcal{N}_{t+1})\right]\right\},\label{bankvalue}
\end{equation}
by choosing capital, reserves, government bonds, and total deposits, subject to its balance sheet, equation (\ref{bankbs}). The bank is also subject to the Gertler--Karadi incentive constraint, requiring its continuation value to cover the gain from diverting productive assets:
\begin{equation}
    V_t(N_t)\geq\lambda_{\mathrm{div}} q_t k_{t+1}, \label{gkic}
\end{equation}
where $\lambda_{\mathrm{div}}>0$ is the fraction of productive assets that bankers can divert. We focus on the financially constrained equilibrium in which the incentive constraint binds, and on interior solutions for capital, reserves, government bonds, and deposits.

Holding deposit composition and prices fixed, the homogeneity of settlement costs and the optimality conditions for interior reserves and government-bond holdings imply
\begin{equation}
    V_t = \nu_t q_t k_{t+1} + \eta_t N_t, \label{bankvaluelinear}
\end{equation}
where $\nu_t$ and $\eta_t$ denote the marginal values of productive assets at given net worth and of net worth at given productive assets, respectively. Appendix \ref{app:banktreasury} provides the conditional derivative definitions and the derivation of the bank treasury's optimality conditions.
Let $\phi_t$ denote bank leverage:
\begin{equation*}
    \phi_t \equiv \frac{q_t k_{t+1}}{N_t}.
\end{equation*}
In deriving the first-order condition for total deposits, we assume that deposits vary proportionally, so that
\begin{equation}
    \frac{\partial T^b_t}{\partial D_{t+1}} = \frac{T^b_t}{D_{t+1}}. \label{proportionaldeposits}
\end{equation}
This proportional expansion defines the bank treasury's marginal funding calculation; deposit composition remains endogenous through retail pricing and customer demand. The marginal value of one additional unit of productive assets is
\begin{align}
    \nu_t\equiv\mathbb{E}_t \Bigg\{\Lambda_{t,t+1}\left[1-\theta_{t+1}+\theta_{t+1}\left(\nu_{t+1}\phi_{t+1}+\eta_{t+1}\right) \right] \Bigg[ &(1-\tau^K_{t+1})R^k_{t+1}+\frac{(q_{t+1}-\delta)\xi^q_{t+1}}{q_t}\notag\\
    &-\frac{R^F_{t+1}/\pi_{t+1}}{1-\varphi C^b_t/D_{t+1}}\Bigg]\Bigg\}.\label{banknu}
\end{align}
An additional unit of productive assets earns its asset return but requires marginal funding. Holding net worth and liquid-asset holdings fixed, the extra deposits also generate settlement costs, increasing the funding required for an additional unit of productive assets. The corresponding reserve and government bond conditions are
\begin{align}
   R^r_{t+1} &= R^F_{t+1} \frac{1+(1-\varphi)C^b_t/(r_{t+1}+\omega_m b^b_{t+1})}{1-\varphi C^b_t/D_{t+1}}, \label{optr2}\\
   R^b_{t+1} &= R^F_{t+1} \frac{1+\omega_m(1-\varphi)C^b_t/(r_{t+1}+\omega_m b^b_{t+1})}{1-\varphi C^b_t/D_{t+1}}. \label{optbb2}
\end{align}
At given net worth and deposit composition, an additional unit of reserves or government bonds reduces settlement costs and so requires less deposit funding than an equal-value productive asset. Since government bonds are less useful for settlement than reserves, $\omega_m<1$ implies that they require a higher return at the optimum.

The marginal value of bank net worth can be written as
\begin{equation}
    \eta_t \equiv \mathbb{E}_t \left\{ \Lambda_{t,t+1} \left[1-\theta_{t+1}+\theta_{t+1}\left(\nu_{t+1}\phi_{t+1}+\eta_{t+1}\right)\right]\frac{R^F_{t+1}/\pi_{t+1}}{1-\varphi C^b_t/D_{t+1}}\right\}. \label{banketa}
\end{equation}
At given asset holdings, an additional unit of bank net worth reduces the need for deposit funding and the settlement costs associated with that funding. When the incentive constraint binds, bank leverage is\footnote{
The interior branch satisfies $1-\varphi C^b_t/D_{t+1}>0$ and $1-(\varphi-1)C^b_t/H^b_t>0$. Positive finite leverage requires $\eta_t>0$ and $\lambda_{\mathrm{div}}>\nu_t$.
}
\begin{equation}
    \phi_t = \frac{\eta_t} {\lambda_{\mathrm{div}}-\nu_t}. \label{bankleverage}
\end{equation}
In steady state the binding constraint and fixed financial contract pin down leverage. During the transition, leverage can change.

%%%%%
\subsubsection{Retail bank} \label{retailbank}
Retail banks set the rates on payment and savings deposits. Combining the bank treasury's funding valuation with the definition of settlement traffic, equation (\ref{banktraffic}), and the settlement-cost technology, equation (\ref{bankcost}), the marginal value of a deposit depends on the settlement traffic generated by an additional unit of that deposit. It follows that the marginal values of household payment deposits, fully payment-active deposits held by stablecoin issuers and firms, and savings deposits are, respectively:
\begin{equation*}
    MV^h_t =R^F_{t+1} \frac{1-a_P\varphi C^b_t/T^b_t} {1-\varphi C^b_t/D_{t+1}}, \quad MV^a_t =R^F_{t+1} \frac{1-\varphi C^b_t/T^b_t} {1-\varphi C^b_t/D_{t+1}}, \quad MV^T_t =R^F_{t+1} \frac{1} {1-\varphi C^b_t/D_{t+1}}.
\end{equation*}
Household payment deposits generate settlement traffic with intensity $a_P$, while deposits held by stablecoin issuers and firms enter settlement traffic one for one. Savings deposits do not generate settlement traffic. Thus, the marginal values capture both the funding provided by each deposit and its marginal contribution to settlement costs.

Define total payment and savings funding as
\begin{equation*}
    Q^P_{t+1} \equiv D^P_{t+1}+n^s_{t+1}+n^f_{t+1}, \qquad Q^T_{t+1} \equiv D^T_{t+1}.
\end{equation*}
Since payment funding contains balances with different settlement intensities, its marginal value is the weighted average
\begin{equation*}
    MV^P_t \equiv \frac{ MV^h_tD^P_{t+1} +MV^a_t(n^s_{t+1}+n^f_{t+1})}{Q^P_{t+1}}.
\end{equation*}
These marginal funding values satisfy
\begin{equation}
    MV^P_t Q^P_{t+1}+MV^T_t Q^T_{t+1} =R^F_{t+1}D_{t+1}. \label{retailfundingaggregation}
\end{equation}
The identity holds for aggregate funding. When a branch changes its own rate, it values each balance it gains or loses at that balance's own credit, $MV^h_t$, $MV^a_t$, or $MV^T_t$.\footnote{
See Appendix \ref{app:retailbank} for derivations of the marginal values and the aggregation identity.}

We assume that deposits held by stablecoin issuers and firms are allocated across banks according to the payment-deposit provider shares, so that $n^s_{j,t+1}=\sigma^P_{j,t}n^s_{t+1}$ and $n^f_{j,t+1}=\sigma^P_{j,t}n^f_{t+1}$.\footnote{
Applying the same switching response to these balances is an assumption about the banking relationships.}
Firm deposits are held fixed in aggregate for the local pricing decision.

We start with the case of flexible rate setting. Each retail bank $j$ takes the marginal funding values, aggregate financial conditions, and the rates offered by the competing banks as given, and maximizes expected discounted deposit margins
\begin{align}
    \mathbb{E}_t\left[\frac{\Lambda_{t,t+1}}{\pi_{t+1}}\right] \Big[&(MV^h_t-R^P_{j,t+1})D^P_{j,t+1} \notag \\
    &+(MV^a_t-R^P_{j,t+1})(n^s_{j,t+1}+n^f_{j,t+1})+(MV^T_t-R^T_{j,t+1})D^T_{j,t+1}\Big], \label{retailflexobj}
\end{align}
by choosing the payment- and savings-deposits rates, $R^P_{j,t+1}$ and $R^T_{j,t+1}$. Appendix \ref{app:retailbank} derives the first-order conditions.

We consider the symmetric equilibrium across banks, with common provider shares $\sigma^P_t$ and $\sigma^T_t$. Similar to the case of stablecoin issuer, a change in either rate affects the bank's deposit funding through two margins. First, households switch across providers within the same deposit category according to condition (\ref{providershareelasticity}). Second, the resulting change in the category user cost induces substitution across monetary assets according to equation (\ref{compensateddemand}). For payment deposits, the latter margin also affects the funding obtained from stablecoin issuers (note that here we assume that the stablecoin backing requirement binds). Since each bank offers both deposit products, it also takes account of how changing one rate shifts balances into or out of its other product.

Using equations (\ref{providershareelasticity}), (\ref{providerratecategorycost}), and (\ref{compensateddemand}), together with the allocation assumptions above, define the coefficients for payment- and savings-deposit rate changes, respectively:
\begin{align*}
    A^P_t & \equiv \alpha_P(1-\sigma^P_t), \quad B^h_{PP,t} \equiv-\sigma^P_t\frac{t_{PP,t}}{Q^P_{t+1}}, \quad B^s_{PP,t} \equiv-\sigma^P_t\lambda^s\frac{t_{sP,t}}{Q^P_{t+1}}, \quad B_{TP,t} \equiv-\sigma^T_t\frac{t_{TP,t}}{Q^P_{t+1}}, \notag \\
    A^T_t & \equiv\alpha_T(1-\sigma^T_t), \quad B_{TT,t} \equiv-\sigma^T_t\frac{t_{TT,t}}{Q^T_{t+1}}, \quad B^h_{PT,t} \equiv-\sigma^P_t\frac{t_{PT,t}}{Q^T_{t+1}}, \quad B^s_{PT,t} \equiv -\sigma^P_t\lambda^s\frac{t_{sT,t}}{Q^T_{t+1}}.
\end{align*}
The $A^P_t$ and $A^T_t$ terms capture switching across providers within the same deposit category. The terms $B^h_{PP,t}$ and $B_{TT,t}$ capture the own-category demand response, while $B_{TP,t}$ and $B^h_{PT,t}$ capture substitution across the bank's payment and savings products. Finally, $B^s_{PP,t}$ and $B^s_{PT,t}$ capture the effect of changes in stablecoin demand on issuer backing deposits.\footnote{
The signs of the cross-product terms are inherited from the corresponding compensated demand responses and need not be imposed \textit{a priori}.}

Using the shadow return, equation (\ref{nompayoff}), the flexible-rate pricing conditions for payment and savings deposit rate become, respectively:
\begin{align}
    A^P_t(MV^P_t-R^P_{t+1})+B^h_{PP,t}(MV^h_t-R^P_{t+1})+B^s_{PP,t}(MV^a_t-R^P_{t+1})&+B_{TP,t}(MV^T_t-R^T_{t+1}) \notag \\
    &=R^e_{t+1}, \label{flexpaymentrate} \\
    (A^T_t+B_{TT,t})(MV^T_t-R^T_{t+1})+B^h_{PT,t}(MV^h_t-R^P_{t+1})&+B^s_{PT,t}(MV^a_t-R^P_{t+1}) \notag \\
    &=R^e_{t+1}. \label{flexsavingsrate}
\end{align}
Each condition balances the cost of raising the rate on existing balances against the value of the resulting funding changes. Provider switching changes all payment balances proportionally and is valued at $MV^P_t$. Category substitution changes household payment deposits and issuer backing separately, so these flows are valued at $MV^h_t$ and $MV^a_t$, respectively. Imperfect switching gives banks market power. Whether a rate lies below the average funding value also depends on the composition of the balances attracted. Without stablecoins the $B^s$ terms vanish.

Next, we consider the case of dynamic rate adjustment. The bank decomposes each rate into a bank-chosen component and a benchmark component:
\begin{align}
    R^P_{t+1} &= X^P_{t+1}+\iota_P\left(R^r_{t+1}-\bar R^r\right), \label{dynRP}\\
    R^T_{t+1} &= X^T_{t+1}+\iota_T\left(R^r_t-\bar R^r\right), \label{dynRT}
\end{align}
where the first term $X^x$ for $x \in \{ P,T\}$ is the bank-chosen component, and the second term is the benchmark with the $\iota_x$ parameters determining the automatic component of pass-through.\footnote{
The payment-deposit rate is indexed to the current reserve rate, while the savings-deposit rate is indexed to its lag. The lag delays the indexation of the savings rate to the reserve rate by one quarter.}

Changing the bank-chosen component is subject to the real adjustment cost
\begin{equation}
    \mathcal{A}^x_t = \frac{\kappa_x}{2\bar S^x}Q^x_t\left(\Delta X^x_t\right)^2, \label{retailadjcost}
\end{equation}
where $Q^x_t$ is the deposit stock inherited at date $t$, $\Delta X^x_t \equiv X^x_{t+1}-X^x_t$, and $\kappa_x \geq 0$ determines the degree of rate stickiness. Each bank pays this cost on its own inherited balances and rate change. Written with aggregate balances, as here, it is the total cost when all banks set the same rates. The cost is scaled by the positive spread
\begin{equation*}
    \bar S^x \equiv \bar R^e-\bar R^x = \frac{\bar\pi}{\beta}-\bar R^x,
\end{equation*}
evaluated in the steady state of the economy without stablecoins and held fixed across economies. Each retail bank maximizes expected discounted deposit margins net of adjustment costs by choosing the sequence $\{X^P_{t+1},X^T_{t+1}\}_{t\geq0}$. The objective and first-order conditions are given in Appendix \ref{app:retailbank}.

For an individual bank, the current choice $X^x_{t+1}$ affects the current adjustment cost through $\Delta X^x_t$, but also next period's adjustment costs through $\Delta X^x_{t+1}$, affecting the deposit stocks $Q^P_{t+1}$ and $Q^T_{t+1}$ that scale those costs. Imposing symmetry after differentiating, using equation (\ref{nompayoff}) and collecting terms as in the flexible-rate case, the dynamic pricing conditions can be rewritten as
\begin{align}
    &\frac{Q^P_{t+1}}{(R^e_{t+1})^2} \Big[ A^P_t(MV^P_t-R^P_{t+1})+B^h_{PP,t}(MV^h_t-R^P_{t+1})+B^s_{PP,t}(MV^a_t-R^P_{t+1}) \notag \\
    &\hspace{5cm} +B_{TP,t}(MV^T_t-R^T_{t+1})-R^e_{t+1} \Big] \notag \\
    & -\frac{\kappa_P}{\bar S^P}Q^P_t\Delta X^P_t+\mathbb{E}_t\Bigg\{ \Lambda_{t,t+1} \Bigg[\frac{\kappa_P}{\bar S^P}Q^P_{t+1}\Delta X^P_{t+1}-\frac{\kappa_P}{2\bar S^P}\frac{Q^P_{t+1}}{R^e_{t+1}}\left(A^P_t+B^h_{PP,t}+B^s_{PP,t}\right)(\Delta X^P_{t+1})^2 \notag \\
    & \hspace{4cm} -\frac{\kappa_T}{2\bar S^T} \frac{Q^P_{t+1}}{R^e_{t+1}} B_{TP,t} (\Delta X^T_{t+1})^2\Bigg]\Bigg\}=0, \label{dynamicpaymentrate} \\
    & \frac{Q^T_{t+1}}{(R^e_{t+1})^2} \Big[ (A^T_t+B_{TT,t})(MV^T_t-R^T_{t+1})+B^h_{PT,t}(MV^h_t-R^P_{t+1})+B^s_{PT,t}(MV^a_t-R^P_{t+1}) -R^e_{t+1}\Big] \notag \\
    & -\frac{\kappa_T}{\bar S^T}Q^T_t\Delta X^T_t+\mathbb{E}_t\Bigg\{ \Lambda_{t,t+1} \Bigg[\frac{\kappa_T}{\bar S^T}Q^T_{t+1}\Delta X^T_{t+1}-\frac{\kappa_P}{2\bar S^P}\frac{Q^T_{t+1}}{R^e_{t+1}}\left(B^h_{PT,t}+B^s_{PT,t}\right)(\Delta X^P_{t+1})^2 \notag\\
    & \hspace{4cm} -\frac{\kappa_T}{2\bar S^T} \frac{Q^T_{t+1}}{R^e_{t+1}} \left(A^T_t+B_{TT,t}\right) (\Delta X^T_{t+1})^2 \Bigg] \Bigg\} = 0. \label{dynamicsavingsrate}
\end{align}
The first term in each condition is the corresponding flexible-rate pricing residual, multiplied by $Q^x_{t+1}/(R^e_{t+1})^2$, for $x\in\{P,T\}$. The second term is the marginal cost of changing the current bank-chosen rate component. The expected terms capture the effect of today's choice on next period's adjustment costs, both through the rate change itself and through the deposit stocks that scale those costs. In steady state, $\Delta X^P=\Delta X^T=0$, and conditions (\ref{dynamicpaymentrate}) and (\ref{dynamicsavingsrate}) reduce to the flexible-rate conditions (\ref{flexpaymentrate}) and (\ref{flexsavingsrate}). The flexible-rate conditions also hold at every date when $\kappa_P=\kappa_T=0$.

%%%%%%%%%%%%%%%%%%%%%% Firms
\subsection{Firms} \label{firms}
The production side follows \textcite{Chen2025}, augmented with a Gertler--Karadi-style capital-quality shock and a working-capital requirement in the spirit of \textcite{Christiano2005}. There are final good firms, intermediate good firms, retail firms, and capital producers. Final good firms aggregate differentiated retail goods into the final good. Intermediate good firms use capital and labor to produce an intermediate input. Retail firms differentiate the intermediate input and set prices subject to Calvo frictions. Capital producers transform investment into new capital subject to adjustment costs.

%%%%%
\subsubsection{Final good firms}
Final good firms are competitive and use differentiated goods, $y^i_t$, to produce the final good, $y_t$. The production technology is
\begin{equation}
    y_t = \left[ \int_0^1 \left(y^i_t\right)^{1-\eta^p}di \right]^{\frac{1}{1-\eta^p}}, \label{fgtechnology}
\end{equation}
where $\eta^p \in (0,1)$ is the inverse of the elasticity of substitution across differentiated goods. The real profit of a final good firm is
\begin{align}
    d_t^f = y_t - \int_0^1 \frac{p_t^iy_t^i}{p_t} di, \label{finalgoodprofits}
\end{align}
where $p_t$ is the price of the final output and $p_t^i$ is the price of differentiated goods indexed by $i$. The firm maximizes its profit by choosing its demand for each good, subject to the technology given by equation (\ref{fgtechnology}). The first-order conditions of the final good firm deliver the demand for differentiated goods
\begin{equation}
    y^i_t = y_t\left(\frac{p^i_t}{p_t}\right)^{-\frac{1}{\eta^p}}, \label{fgdemand}
\end{equation}
and the corresponding final-good price index is
\begin{equation}
p_t = \left[ \int_0^1 \left(p^i_t\right)^{\frac{\eta^p-1}{\eta^p}}di \right]^{\frac{\eta^p}{\eta^p-1}}. \label{fgpriceindex}
\end{equation}

%%%%%
\subsubsection{Intermediate good firms}
Competitive intermediate good firms produce a homogeneous intermediate good, $y^m_t$, using capital and labor. The production function is
\begin{equation}
    y^m_t = a_t \left( \xi^q_t k_t \right)^\alpha l_t^{1-\alpha},
\label{intermediateproduction}
\end{equation}
where $a_t$ is productivity, $k_t$ is aggregate capital used in production, $l_t$ is labor demand, and $\alpha\in(0,1)$ is the capital share of output. The productivity shock follows a log AR(1) process of the form
\begin{align}
     \ln(a_t) = (1-\rho_a)\ln(\bar{a}) + \rho_a \ln(a_{t-1}) + \varepsilon^a_t, \label{productivityprocess}
\end{align}
where $\bar{a}$ is the steady-state level of productivity; $\rho_a$ is the persistence parameter; and $\varepsilon^a_t$ is the exogenous one-time innovation.

We assume that intermediate good firms must hold payment deposits to finance a fraction of their wage bill:
\begin{equation}
    n^f_{t+1} \geq \psi_w w_t l_t, \label{nf}
\end{equation}
where $\psi_w \geq 0$ determines the working-capital requirement. Since payment deposits have a positive user cost, the constraint binds at the optimum.

The intermediate good is sold to retail firms at price $p^m_t$. The intermediate good firm real profit is
\begin{equation}
    d^m_t = \frac{y^m_t p^m_t}{p_t} - q_{t-1}k_tR^k_t - w_tl_t -p^P_t n^f_{t+1}, \label{intermediateprofits}
\end{equation}
where $p^P_t$ is the payment-deposit user cost, equation (\ref{usercostdp}). The firm's first-order condition with respect to labor is
\begin{equation}
    w_t\left(1+\psi_w p^P_t\right) = (1-\alpha)\frac{p^m_t}{p_t}  a_t \left(\frac{\xi^q_tk_t}{l_t}\right)^\alpha. \label{labordemand}
\end{equation}
The first-order condition with respect to capital defines the real rental return on capital:
\begin{equation}
    R^k_t = \frac{\alpha\frac{p^m_t}{p_t}a_t\left(\frac{\xi^q_t k_t}{l_t}\right)^{\alpha-1}\xi^q_t}{q_{t-1}}. \label{capitalreturn}
\end{equation}

%%%%%
\subsubsection{Retail firms}
Each good variety $i\in [0,1]$ is produced by a monopolistically competitive retail firm. The retail firm buys the homogeneous intermediate goods and costlessly transforms one unit of this input into one unit of its variety. The retail firm real profit is
\begin{equation}
    d^{r,i}_t = \left( \frac{p^i_t - p^m_t}{p_t} \right)y^i_t. \label{retailprofits}
\end{equation}
Nominal rigidity follows \textcite{Calvo1983} and \textcite{Yun1996}. In each period, a retail firm can reset its price with probability $1-\theta_p$, while with probability $\theta_p$ it keeps its previous price unchanged. A firm that can reset chooses $p^{r}_t$ to maximize the expected discounted value of profits subject to the demand schedule in equation (\ref{fgdemand}). Let
\begin{equation}
    \pi^r_t \equiv \frac{p^r_t}{p_{t-1}}
\end{equation}
denote reset inflation. The retail firm's optimal reset price can be written as
\begin{equation}
 \pi^r_t = \frac{1}{1-\eta^p} \pi_t \frac{x_{1,t}}{x_{2,t}}, \label{resetinflation}
\end{equation}
where
\begin{align}
    x_{1,t} &= \lambda^{BC}_t y_t\frac{p^m_t}{p_t} + \theta_p\beta \mathbb{E}_t\left[ \pi_{t+1}^{\frac{1}{\eta^p}}x_{1,t+1} \right], \label{x1retail} \\
    x_{2,t} &= \lambda^{BC}_t y_t + \theta_p\beta \mathbb{E}_t\left[ \pi_{t+1}^{\frac{1}{\eta^p}-1}x_{2,t+1} \right]. \label{x2retail}
\end{align}

%%%%%
\subsubsection{Capital producers}
Competitive capital producers buy undepreciated capital at the end of each period, make investment decisions, and sell newly built capital to banks. Let $I^n_t$ denote net investment. Banks bear replacement costs at unit cost, so the value of surviving capital net of replacement is $(q_t-\delta)\xi_t^q k_t$. Gross investment, $I_t$, is
\begin{equation}
    I_t = I^n_t + \delta \xi^q_t k_t. \label{grossinvestment}
\end{equation}
Capital producer real profits are
\begin{equation}
    d^c_t = (q_t-1)I^n_t - \frac{\kappa_I}{2} \left[ \ln\left( \frac{I^n_t+\bar{I}}{I^n_{t-1}+\bar{I}} \right) \right]^2 (I^n_t+\bar{I}), \label{capitalproducerprofits}
\end{equation}
where $\kappa_I\geq0$ controls investment adjustment costs and $\bar{I}$ is a fixed reference level for gross investment. The capital producer chooses net investment to maximize the expected discounted value of profits. The first-order condition yields the price of capital:
\begin{align}
    q_t = 1 + \frac{\kappa_I}{2} \left[ \ln\left( \frac{I^n_t+\bar{I}}{I^n_{t-1}+\bar{I}} \right) \right]^2+\kappa_I \ln\left( \frac{I^n_t+\bar{I}}{I^n_{t-1}+\bar{I}} \right) - \mathbb{E}_t \left[ \Lambda_{t,t+1} \kappa_I \ln\left( \frac{I^n_{t+1}+\bar{I}}{I^n_t+\bar{I}} \right) \frac{I^n_{t+1}+\bar{I}}{I^n_t+\bar{I}} \right]. \label{capitalprice}
\end{align}

%%%%%%%%%%%%%%%%%%%%%% Govt
\subsection{Consolidated government}
The consolidated government issues bonds, reserves, and cash to finance its primary deficit and interest payments on existing liabilities, net of returns on its assets. The bond stock $b_{t+1}$ is the debt held outside the central bank. Bonds held by the central bank cancel on consolidation. The budget constraint is
\begin{align}
    b_{t+1}+r_{t+1}+m^c_{t+1} = g_t-T_t + \frac{b_tR^b_t + r_tR_t^r + m^c_t}{\pi_t}, \label{govbc}
\end{align}
where $g_t$ is government spending and $T_t$ is total tax revenue equal to
\begin{equation}
    T_t \equiv \tau^N_t w_t l_t + \tau^K_t q_{t-1} R^k_t k_t. \label{tottax}
\end{equation}
Define the government debt-to-output ratio as
\begin{equation}
    d^g_t \equiv \frac{b_{t+1}}{y_t}. \label{govdebtoutput}
\end{equation}
Government spending follows the fiscal rule
\begin{equation}
    \ln\left(\frac{g_t}{g_0}\right) = \rho_g \ln\left(\frac{g_{t-1}}{g_0}\right) -(1-\rho_g)\phi_{gy}\ln\left(\frac{y_t}{\bar{y}}\right) -(1-\rho_g)\phi_{gb}\left(\frac{d^g_t}{\tilde d^g}-1\right) +\varepsilon^g_t. \label{govspendingrule}
\end{equation}
Labor- and capital-income tax rates evolve as follows:
\begin{align}
    \tau^N_t &= \tau_0^N +\rho_N\left(\tau^N_{t-1}-\tau_0^N\right) +(1-\rho_N)\phi_{Nb}\left(\frac{d^g_t}{\tilde d^g}-1\right) +(1-\rho_N)\phi_{Ny}\ln\left(\frac{y_t}{\bar{y}}\right) +\varepsilon^N_t, \label{ltaxrule} \\
    \tau^K_t &= \tau_0^K +\rho_K\left(\tau^K_{t-1}-\tau_0^K\right) +(1-\rho_K)\phi_{Kb}\left(\frac{d^g_t}{\tilde d^g}-1\right) +(1-\rho_K)\phi_{Ky}\ln\left(\frac{y_t}{\bar{y}}\right) +\varepsilon^K_t, \label{ktaxrule}
\end{align}
Here $\bar y$ denotes each economy's own non-stochastic steady-state output. The spending rule, and the reserve-rate rule below, respond to deviations from this level, so a permanent difference in output across economies leaves them unchanged. The constants $g_0$, $\tau_0^N$, and $\tau_0^K$ are intercepts common to all three economies, and need not equal steady-state values. The output coefficients in the tax rules are zero in our calibration. The parameters $\rho_g$, $\rho_N$, and $\rho_K$ govern persistence, the $\phi$ parameters determine the responses of spending and tax rates to deviations of output from its steady state and of government debt from its reference value, $\tilde d^g$, and $\varepsilon^g_t$, $\varepsilon^N_t$, and $\varepsilon^K_t$ are fiscal policy shocks. With positive debt feedback, spending falls and tax rates rise when government debt is above its reference value. This feedback is intended to stabilize debt. We check determinacy under the fiscal rules and the reserve-rate rule jointly.

We assume an ample-reserve monetary policy system in which the central bank sets the nominal interest rate on reserves (IOR) according to
\begin{equation}
    \ln(R^r_{t+1}) = (1-\rho_r)\ln(\bar R^r) +\rho_r\ln(R^r_t) +(1-\rho_r)\left[\theta_\pi\ln\left(\frac{\pi_t}{\bar\pi}\right)+\theta_y\ln\left(\frac{y_t}{\bar y}\right)\right]+\varepsilon^r_t, \label{reserveraterule}
\end{equation}
where $\bar R^r$ is the steady-state reserve rate, common to all three economies in the baseline, $\rho_r \in [0,1)$ governs interest-rate smoothing, $\theta_\pi \geq 0$ and $\theta_y \geq 0$ determine the responses to inflation and output, respectively, and $\varepsilon^r_t$ is a monetary policy shock. The central bank separately supplies reserves according to the quantity rule
\begin{equation}
    \ln\left(\frac{r_{t+1}}{\bar r}\right) = \mu_r\left[\ln\left(\frac{r_t}{\bar r}\right)-\ln\left(\frac{\pi_t}{\bar\pi}\right)\right], \label{reservequantityrule}
\end{equation}
where $\bar r$ is the steady-state level of reserves. In the baseline we set the steady-state reserve rate and solve for the stock banks demand at that rate, setting $\bar r$ to this stock in each economy. The parameter $\mu_r \in [0,1)$ governs the persistence of reserve supply. The interest rate on reserves and the quantity of reserves are separate instruments, as in the floor-system logic of \textcite{Curdia2011}. Once the steady state is set, the quantity rule determines aggregate reserves after shocks. The normal-times calibration has no active central-bank lending margin. Banks can trade reserves among themselves but cannot change their aggregate supply. In the comparisons below, the central bank either supplies the reserves banks want at a common rate or holds its assets fixed relative to GDP and lets the reserve rate adjust.

Households hold neither reserves nor government bonds. A change in the reserve rate nevertheless alters the return on bank assets and the marginal value of deposit funding, inducing banks to change the rates offered to depositors. These rates change household money demand and firms' working-capital costs, and thereby expenditure and marginal cost. This is the short-rate disconnect logic of \textcite{Lenel2019}.

%%%%%%%%%%%%%%%%%%%%%% MC and agg
\subsection{Market clearing and aggregation}
Aggregating over all differentiated goods gives
\begin{align}
    y_t^m =\int_0^1 y_t^i di = y_t\int_0^1 \left(\frac{p_t^i}{p_t}\right)^{-\frac{1}{\eta^p}} di,
\end{align}
from which we find an expression for aggregate output $y_t$
\begin{align}
    y_t = \frac{a_t \left(\xi^q_t k_t \right)^\alpha l_t^{1-\alpha}}{v_t^p},
\end{align}
and price dispersion
\begin{align}
    v_t^p = \int_0^1 \left(\frac{p_t^i}{p_t}\right)^{-\frac{1}{\eta^p}} di = (1-\theta_p)\left(\frac{\pi_t}{\pi_t^r}\right)^{\frac{1}{\eta^p}}+\theta_p \pi_t^{\frac{1}{\eta^p}} v_{t-1}^p.
\end{align}
Using the aggregate price index (\ref{fgpriceindex}) and the Calvo assumption implies
\begin{equation}
    \pi_t^{1-\frac{1}{\eta^p}} = (1-\theta_p)(\pi^r_t)^{1-\frac{1}{\eta^p}} + \theta_p. \label{priceindexcalvo}
\end{equation}

Total deposits are held by households, stablecoin issuers, and firms, and the deposit market clears according to equation (\ref{totbankdep}). Government bonds outside the central bank are held by banks, stablecoin issuers, and other investors who hold a fixed share.\footnote{
Other investors hold a fixed share of the bonds outside the central bank. This is an assumption about their portfolios, which we relax in Section~\ref{s:results:capital}.
} Bond market clearing is
\begin{equation}
     b_{t+1}=b^b_{t+1}+b^s_{t+1}+b^o_{t+1},
\end{equation}
where other investors absorb a fixed share $\chi^f \in[0,1)$ of the bonds held outside the central bank, $b^o_{t+1}=\chi^f b_{t+1}$, so that
\begin{equation}
    (1-\chi^f)b_{t+1}=b^b_{t+1}+b^s_{t+1}. \label{bclear}
\end{equation}
On the binding backing branch, equations (\ref{scbs}) and (\ref{db}) imply $b^s_{t+1}=(1-\lambda^s)s_{t+1}$, so that bank bond holdings are
\begin{equation}
    b^b_{t+1}=(1-\chi^f)b_{t+1}-(1-\lambda^s)s_{t+1}. \label{bankbonds}
\end{equation}
With the stock of government debt and the other investors' share fixed, each bond acquired by stablecoin issuers reduces bank bond holdings one for one. Through condition (\ref{optbb2}), this reallocation changes banks' settlement capacity and hence the government bond rate.

Total distributed income to the household must be equal to the sum of profits from firms and stablecoin issuers, distributed earnings from banks, the net cash flow from other investors, and the share of the management charge that returns to households:
\begin{equation}
    d_t = d^f_t+\widetilde d^m_t+\int_0^1 d^{r,i}_t\,di+d^c_t+d^b_t+d^s_t+d^o_t+(1-\zeta)\tau^{cat}_t s_{t+1}.
\end{equation}
The profits of final good, retail, and capital-producing firms correspond to equations (\ref{finalgoodprofits}), (\ref{retailprofits}), and (\ref{capitalproducerprofits}), respectively. The realized profit of the intermediate good firm differs from equation (\ref{intermediateprofits}) because it records the actual cash flows associated with working-capital deposits:
\begin{equation}
    \widetilde d^m_t = \frac{p^m_t}{p_t}y^m_t -q_{t-1}R^k_tk_t-w_tl_t+\frac{R^P_t n^f_t}{\pi_t}-n^f_{t+1}.
\end{equation}
Distributed income from the banking sector is
\begin{equation}
    d^b_t=\frac{(R^F_t-R^P_t)Q^P_t+(R^F_t-R^T_t)Q^T_t}{\pi_t}-\mathcal A^P_t-\mathcal A^T_t+\mathcal N_t-N_t,
\end{equation}
where $\mathcal N_t-N_t=(1-\theta_t)\mathcal N_t-\omega_{\mathrm{entry}}q_tk_t$ is the net transfer associated with exiting and entering bankers. Realized stablecoin-issuer profit is
\begin{equation}
    d^s_t=\frac{R^b_t b^s_t+R^P_t n^s_t-R^s_t s_t}{\pi_t}-C^s_t.
\end{equation}
The net cash flow of other investors is
\begin{equation}
     d^o_t = \frac{R^b_t b^o_t}{\pi_t} -b^o_{t+1}.
\end{equation}

Lastly, combining the budget constraints of all sectors with the market-clearing conditions gives the aggregate resource constraint (Walras' law)
\begin{align}
    c_t + I_t + g_t &= y_t - \frac{\kappa_I}{2} \left[ \ln\left( \frac{I^n_t+\bar{I}}{I^n_{t-1}+\bar{I}} \right) \right]^2 (I^n_t+\bar{I}) \notag \\
    &\quad - C^b_t-C^s_t-\mathcal A^P_t-\mathcal A^T_t-\zeta\tau^{cat}_t s_{t+1}, \label{aggrc}
\end{align}
where the terms subtracted from output are investment adjustment costs, bank settlement costs, stablecoin operating costs, payment- and savings-deposit rate adjustment costs, and the resource cost of managing stablecoins, respectively, and the law of motion for capital
\begin{equation}
    k_{t+1}= \xi^q_tk_t+I^n_t.
\end{equation}

%%%%%%%%%%%%%%%%%%%%%% Structural shocks
\subsection{Structural shocks} \label{shocks}
We consider shocks to productivity, government spending, labor- and capital-income tax rates, monetary policy, capital quality, banker survival, and payment needs. Productivity follows equation (\ref{productivityprocess}). The fiscal and monetary policy rules are given by equations (\ref{govspendingrule})--(\ref{ktaxrule}), and (\ref{reserveraterule}), respectively. Capital quality, $\xi^q_t$, and banker survival, $\theta_t$, follow AR(1) processes of the form
\begin{align}
    \ln(\xi^q_t) &= (1-\rho_{\xi})\ln(\bar{\xi}^q) + \rho_{\xi}\ln(\xi^q_{t-1}) + \varepsilon^{\xi}_t, \label{capitalqualityprocess}\\
    \theta_t &= (1-\rho_{\theta})\bar{\theta} + \rho_{\theta}\theta_{t-1} - \varepsilon^{\theta}_t, \label{bankersurvivalprocess}
\end{align}
where $\bar{\xi}^q$ and $\bar{\theta}$ are the steady-state values; $\rho_{\xi},\rho_{\theta}\in[0,1)$ are the persistence parameters; and $\varepsilon^{\xi}_t$ and $\varepsilon^{\theta}_t$ are the exogenous innovations. A positive $\varepsilon^{\theta}_t$ captures an increase in banker payouts, reducing the fraction of surviving bankers. We restrict attention to local fluctuations for which $\theta_t\in(0,1)$.

A positive payment-needs shock $z_t$ raises the payment liquidity needed for a given purchase. In (\ref{liqserv}) we replace $L^{pay}_{t+1}$ by $e^{-z_t}L^{pay}_{t+1}$, leaving savings services unchanged, and set $z_t=\rho_z z_{t-1}+\varepsilon^z_t$. The household's conditions in Appendix~\ref{app:hhs} then hold with $\mathcal{C}^L$ and its derivatives evaluated at $e^{-z_t}L^{pay}_{t+1}$, and with $e^{-z_t}\mathcal{C}^L_{1,t}$ in place of $\mathcal{C}^L_{1,t}$. The shock has zero variance in the calibration, and we use it only in Section~\ref{s:results:capital}.

\section{Elasticity of money and stablecoin backing} \label{s:elasticity}
We measure the monetary system's elasticity relative to a specific shock. When payment needs rise, we look at both the increase in payment liquidity and the cost of obtaining it. When a shock impairs banks, we ask how much of the loss of payment liquidity stablecoins replace. Cash, payment deposits, and stablecoins respond differently to a given shock, and one unit of each does not contribute equally to payment liquidity, $L^{pay}$. We measure the response of payment liquidity by weighting each balance by its marginal contribution. We omit time subscripts in this section. Let $x_i$, $i\in\{c,P,s\}$, denote cash, payment deposits, and stablecoins, and let $\mathcal{M}_i\equiv\partial L^{pay}/\partial x_i$ denote the marginal contribution of money $i$ to payment liquidity, computed from the aggregators (\ref{dmagg}) and (\ref{payliqagg}) and evaluated at the steady state of the economy considered (without, with unremunerated, or with remunerated stablecoins). For an innovation $\varepsilon$ to any of the structural shocks, the first-order response of payment liquidity is
\begin{equation*}
    \frac{\partial L^{pay}}{\partial \varepsilon} = \sum_{i}\mathcal{M}_i\frac{\partial x_i}{\partial \varepsilon},
\end{equation*}
where each term in the sum is the contribution of money $i$. In percentage deviations from steady state,
\begin{equation}
    \frac{\partial \ln L^{pay}}{\partial \varepsilon} = \sum_{i}\frac{\mathcal{M}_i x_i}{L^{pay}}\frac{\partial \ln x_i}{\partial \varepsilon}. \label{payliqresponsepct}
\end{equation}
Since $L^{pay}$ is homogeneous of degree one in the three balances, the marginal liquidity weights $\mathcal{M}_i x_i/L^{pay}$ sum to one. In the economy without stablecoins, the sums run over $c$ and $P$. We refer to this equilibrium response as the elasticity of money with respect to the shock. It depends on how households, banks, issuers, and policy react to the shock, so it does not trace out a supply curve. The substitution elasticities $\eta^C$ and $\eta^D$ are preference parameters, which help determine the weights and the portfolio responses.

Equation (\ref{payliqresponsepct}) separates the contribution of stablecoins from that of cash and payment deposits. Consider a shock after which cash and payment deposits contribute less to payment liquidity while stablecoin balances rise. In an economy with stablecoins, unremunerated or remunerated, let $\mathcal{I}$ and $\mathcal{O}$ denote the percentage loss of payment liquidity from cash and payment deposits, and the percentage contribution of stablecoins, respectively. Write $\widehat x_i=100\,\Delta\ln x_i$ for the first-order percentage response at a given horizon to the stated innovation, including its sign and size. Then
\begin{equation*}
    \mathcal{I} \equiv -\sum_{i\in\{c,P\}}\frac{\mathcal{M}_i x_i}{L^{pay}}\widehat x_i > 0, \qquad \mathcal{O} \equiv \frac{\mathcal{M}_s s}{L^{pay}}\widehat s > 0,
\end{equation*}
where hats denote percentage deviations from the steady state of that economy. The net loss of payment liquidity is
\begin{equation}
    \mathcal{D} = \mathcal{I} - \mathcal{O} = (1-\theta^s)\mathcal{I}, \qquad \theta^s \equiv \frac{\mathcal{O}}{\mathcal{I}}. \label{netloss}
\end{equation}
The replacement rate $\theta^s$ measures gross replacement: the fraction of the loss from cash and payment deposits that stablecoins replace. Let $\mathcal{D}_0$ denote the net loss after the same innovation in the economy without stablecoins, where $\mathcal{D}_0=\mathcal{I}_0$ because $\mathcal{O}_0=0$. Stablecoins improve the net resilience of payment liquidity when $\mathcal{D}<\mathcal{D}_0$, that is, when
\begin{equation}
    \theta^s > 1-\frac{\mathcal{D}_0}{\mathcal{I}}. \label{resiliencetest}
\end{equation}
A positive replacement rate, even a large one, need not satisfy this condition. Stablecoin entry also changes the contraction of cash and payment deposits, through household substitution, bank funding, settlement costs, and general equilibrium effects. When it amplifies that contraction, so that $\mathcal{I}>\mathcal{I}_0=\mathcal{D}_0$, the replacement rate must exceed a positive threshold. Savings deposits are a separate margin. They do not enter $L^{pay}$, but they contribute to the liquidity services required by the CIA constraint (\ref{bindingcia}). Savings deposits can rise while payment liquidity falls. This supports consumption and bank funding, but it does not replace payment liquidity.

Stablecoin expansion also requires backing assets. Bond-market clearing (\ref{bclear}), with $b^o=\chi^f b$, and the binding backing requirement, $b^s=(1-\lambda^s)s$, imply that changes in stablecoin issuance satisfy
\begin{equation}
    \Delta s = \frac{\Delta b-\Delta b^b-\Delta b^o}{1-\lambda^s}. \label{backingchange}
\end{equation}
Each bond held by issuers backs $1/(1-\lambda^s)$ stablecoins, since a fraction $\lambda^s$ of each stablecoin is backed by deposits. In the experiment with a fixed stock of bonds outside the central bank and a fixed share for other investors, $\Delta b=\Delta b^o=0$, and issuers can expand only by acquiring bonds released by banks. Stablecoin supply can then grow without an increase in bonds held outside the central bank. If other investors respond to yields, they can also buy or sell bonds at fixed $b$ (Section~\ref{s:results:capital}). Along a response with $db\ne 0$, let $\chi^b\equiv db^b/db$ and $\chi^s\equiv db^s/db$ denote the changes in bank and issuer holdings per unit change in debt. These ratios can be negative. With other investors holding a fixed share, $\chi^b+\chi^s+\chi^f=1$. It follows that
\begin{equation*}
    \frac{ds}{db} = \frac{\chi^s}{1-\lambda^s}.
\end{equation*}
New government debt expands stablecoin backing only to the extent that issuers acquire the new bonds and households demand the corresponding stablecoins. Government borrowing is neither necessary nor sufficient for stablecoin expansion.

The same reallocation affects banks. With $n^s=\lambda^s s$, settlement traffic (\ref{banktraffic}) falls when the decline in household payment deposits, $a_P D^P$, exceeds the traffic created by issuer backing deposits and any change in firms' deposits. With the bond stock and outside share fixed, each bond acquired by issuers reduces bank bond holdings by one. The change in settlement assets (\ref{banksettlementassets}) also depends on reserves: $\Delta H^b=\Delta r+\omega_m\Delta b^b$. For a given issue, more deposit backing returns more funding to banks and adds to their traffic, but requires fewer bonds. The net effect on settlement costs (\ref{bankcost}) depends on how traffic changes relative to settlement assets, so a higher deposit-backing share has no simple monotone effect.

The quantity measures above and the household's unit costs of liquidity services answer different questions. $P^{pay}$ is the unit cost of obtaining payment liquidity, while $P^L$ also includes the services of savings deposits and enters household decisions as a wedge, equation (\ref{liquiditywedge}). A household can face a smaller increase in $P^L$ and still choose less payment liquidity if savings services become relatively cheaper.

\section{Calibration} \label{s:calibration}
We calibrate the model to the euro area and interpret each model period as a quarter. Table \ref{tab:calibration} reports the structural and policy parameters in Panel A and the baseline moments without stablecoins in Panel B. The full parameter list is in Appendix~\ref{app:parameters}. We calibrate the economy without stablecoins and keep its structural parameters fixed when introducing either contract, except where we specify a sensitivity exercise. In particular, the parameters of the bank's financial contract are not recalibrated after stablecoin entry, so that spreads, reserve demand, and output can change, but steady-state leverage remains four on the binding branch. Money stocks, shares of transaction values, and the weights in the liquidity aggregators are different objects. We use deposit stocks to measure portfolio shares, and we have no independent estimate of the service weight on stablecoins. Deposit stocks, bank assets, and cash are taken from the European Central Bank (ECB) balance sheet item statistics, deposit rates from the ECB MFI interest rate statistics, and reserve balances from the ECB internal liquidity management data.

Payment deposits are measured by household overnight deposits, and savings deposits combine notice and term deposits. In the steady state, payment deposits account for 55.8\% of household deposits, matching the June 2026 stock share. Following \textcite{Gerali2010}, we separate steady-state deposit margins from the dynamic adjustment of deposit rates. The money and deposit wedges follow the moment-based discipline in \textcite{Piazzesi2022}. In the steady state, the spread between the reserve rate and the average deposit rate is about 250 basis points, within the target range of 230--275 basis points. The adjustment-cost and benchmark parameters, $\kappa_P=161.4$, $\kappa_T=0.600$, $\iota_P=0.15$, and $\iota_T=0.9625$, are calibrated to the pass-through of the policy rate to deposit rates. We divide the cumulative log response of each gross deposit rate by the cumulative log response of the reserve rate, summing over the first one, four, or eight quarters including impact. The empirical references describe cumulative deposit-rate changes relative to the policy-rate change over the same horizons. We fit the product-specific paths directly. The deposit-rate data also include deposits of non-financial corporations and use a payment-deposit weight of 59.71\%, while the household quantity weight is kept separate. The resulting pass-through targets for payment deposits are 0.15, 0.23, and 0.25 on impact and after four and eight quarters, and the corresponding targets for savings deposits are 0.30, 0.55, and 0.60. The corresponding model values are 0.166, 0.211, and 0.305 for payment deposits and 0.327, 0.521, and 0.545 for savings deposits. The fit is weakest at eight quarters. We also used the fixed-weight average when choosing among calibrations, so it is not an independent test. Its fitted path is 0.231, 0.336, and 0.402, against the empirical references 0.22, 0.35, and 0.40.

Following \textcite{Gertler2011}, the steady-state banker survival rate is $\bar\theta=0.972$. Given this horizon, $\lambda_{\mathrm{div}}=0.363$ and $\omega_{\mathrm{entry}}=0.00363$ are jointly calibrated to a productive-asset leverage of four and an annual productive spread of 100 basis points. Deposits account for 77.7\% of bank assets, within the target range of 75--81\%. Reserves account for 4.4\% of bank assets, below the reference band of 6.0--7.5\%, and cash amounts to 15.3\% of annual GDP, above the reference band of 9--12\%. The implied annual payment-deposit rate is $-0.28\%$ without stablecoins and $-0.23\%$ with either contract at matched adoption. The average spread does not discipline each rate separately. These negative rates make payment deposits more costly to hold than cash, though they still provide payment services.

We treat the stablecoin management charge and the deposit-backing share as scenario parameters. The minimum deposit-backing share is set to $\lambda^s=0.6$, a case motivated by MiCA for significant e-money tokens, and the management charge to $\tau^{cat}=0.06$. The remunerated contract is hypothetical under MiCA. We vary backing separately from the permission to pay interest. In experiments with a common management charge, adoption emerges in equilibrium. In matched-adoption experiments, the management charge is adjusted to isolate the effect of remuneration at a given adoption share of annual GDP. The outer substitution elasticity between payment liquidity and savings convenience is about 11.9 in the selected calibration. It is not tightly estimated and matters for the extent to which households switch toward savings when payment liquidity falls.

The discount factor, the capital share, the depreciation rate, and the probability of not being able to adjust the price take standard values: $\beta=0.995$, $\alpha=0.33$, $\delta=0.025$, and $\theta_p=0.8$. The inflation target is 2\% per year, and the reserve-rate rule has smoothing $\rho_r=0.8$ and responses $\theta_\pi=1.5$ and $\theta_y=0.125$ to inflation and output. We set the annualized reserve rate to 2.91\% in all three economies, its value in the calibration without stablecoins. The fiscal rules respond to deviations of the debt-to-output ratio from its reference value, $\tilde d^g=3.6$. This corresponds to 90\% of annual GDP. The actual ratio of debt outside the central bank to annual GDP is 84.5\% without stablecoins. We choose the labor-tax intercept to balance the budget in that economy and set the spending intercept to preserve its level of purchases when the output gap is zero. We keep both intercepts fixed across economies. The debt response then allows spending and taxes to differ in steady state.

\begin{table}[htbp]
\centering
\caption{Calibration summary}
\label{tab:calibration}
\vskip 0.5em
\resizebox{\textwidth}{!}{
    \begin{threeparttable}
    \begin{tabular}{l*{2}{c}}
    \toprule \toprule
    \multicolumn{1}{c}{Object}&\multicolumn{1}{c}{Value}&\multicolumn{1}{c}{Source/Motivation}\\
    \midrule
    \multicolumn{3}{l}{\textit{Panel A: structural and policy parameters}}\\
    Discount factor, $\beta$ & $0.995$ & Standard\\
    Inflation target, $\bar{\pi}$ & 2\% annual & Standard\\
    Capital share, $\alpha$ & $0.33$ & Standard\\
    Depreciation rate, $\delta$ & $0.025$ & Standard\\
    Probability of fixed price, $\theta_p$ & $0.80$ & Standard\\
    Reserve-rate rule, $(\rho_r,\theta_\pi,\theta_y)$ & $(0.80, 1.50, 0.125)$ & Baseline policy scenario\\
    Debt-to-output ratio, $\tilde d^g$ & $3.6$ & Fiscal-rule reference\\
    Banker survival rate, $\bar{\theta}$ & $0.972$ & \textcite{Gertler2011}\\
    Financial contract, $(\lambda_{\mathrm{div}},\omega_{\mathrm{entry}})$ & $(0.363, 0.00363)$ & Leverage $=4$, spread $=100$ bp\\
    Rate-adjustment costs, $(\kappa_P,\kappa_T)$ & $(161.4, 0.600)$ & Pass-through targets\\
    Benchmark links, $(\iota_P,\iota_T)$ & $(0.15, 0.9625)$ & Pass-through targets\\
    Minimum deposit-backing share, $\lambda^s$ & $0.6$ & MiCA-motivated\\
    Stablecoin management charge, $\tau^{cat}$ & $0.06$ & Scenario parameter\\
    Resource share, $\zeta$ & $0$ & Varied from 0 to 1\\
    \midrule
    \multicolumn{3}{l}{\textit{Panel B: baseline monetary and banking moments without stablecoins}}\\
    Deposits / bank assets & 77.7\% & Target range 75--81\%\\
    Cash / annual GDP & 15.3\% & Reference band 9--12\%\\
    Reserves / bank assets & 4.4\% & Reference band 6.0--7.5\%\\
    Household payment-deposit share & 55.8\% & June 2026 stock share\\
    Reserve rate--deposit rate spread & about 250 bp & Target range 230--275 bp\\
    Pass-through: impact / 4q / 8q & $0.231$ / $0.336$ / $0.402$ & Data: $0.22$ / $0.35$ / $0.40$\\
    Leverage / annual spread & $4$ / 100 bp & Matched by construction\\
    \bottomrule
    \end{tabular}
\end{threeparttable}

}
\vskip 1em
\begin{minipage}{\textwidth}
    \footnotesize
    \textit{Note}: Panel B reports the steady state of the economy without stablecoins and, for pass-through, its first-order path. The spread and the pass-through refer to the average deposit rate with fixed weights. Reference bands for cash and reserves are not targets.
\end{minipage}
\end{table}

Business-cycle fluctuations come from shocks to productivity, government spending, the labor- and capital-income tax rates, the reserve rate, capital quality, and banker survival. The persistence parameters are 0.9 for productivity and for the government-spending and tax rules, 0.8 for the reserve-rate rule, 0.66 for capital quality, and 0.5 for banker survival. The standard deviations of the innovations are 0.007 for productivity, 0.005 for government spending, 0.001 for each tax rate, 0.001 for the reserve rate, which corresponds to 10 basis points per quarter, 0.005 for capital quality, and 0.01 for banker survival. The innovations are uncorrelated. We use all seven shocks to compute second moments and welfare. The payment-needs shock of Section~\ref{shocks} is used only in Section~\ref{s:results:capital} and does not enter these calculations. Impulse responses use single innovations of the same size.

\paragraph{Stablecoin holdings.} \label{sec:adoption}
We now ask what stablecoin holdings reveal about the management charge and about how useful stablecoins are for payments. We assume that holdings are widespread and individual balances modest. At an illustrative annual GDP of 40,000 euros per person, the common charge implies balances of about 380 and 440 euros per person without and with remuneration. A quarterly charge of 6\% amounts to 23--26 euros. This gives a sense of the cost of a more secure wallet and associated services relative to a bank account. We approximate the extra cost locally as proportional to balances. A fixed setup cost would matter only for whether households hold stablecoins at all.

The management charge is incremental to the cost of securing a bank account, for which we have no separate estimate, and distinct from the issuer's operating costs. In the baseline the charge is returned to households in full. We also vary the share $\zeta$ spent on resources. For a balance of 400 euros, $\zeta=0.5$ means that 12 of the 24 euros paid each quarter cover equipment, software, and support, and 12 return to households as profits. This is only an illustration; we have no estimate of providers' margins.

How useful a stablecoin is for payments is a separate question. Wider merchant acceptance makes a balance more useful even if the cost of managing it is unchanged. This usefulness is the weight $\vartheta_s$ on stablecoins in (\ref{dmagg}). The household's optimality conditions imply
\begin{equation*}
\frac{s_{t+1}}{a_P D^P_{t+1}} =
\left[
\frac{\vartheta_s}{\mu^D}\,
\frac{p^P_t/a_P}{p^s_t}
\right]^{\eta^D},
\qquad p^s_t=1-\frac{R^s_{t+1}}{R^e_{t+1}}+\tau^{cat}_t .
\end{equation*}
The first ratio is the relative usefulness of stablecoins, and the second is the cost of payment deposits relative to stablecoins per unit of payment services. At given rates, a more useful but more expensive stablecoin can generate the same ratio of stablecoins to payment deposits as a less useful but cheaper one, so one observation on holdings cannot pin down both parameters. Matching the stock relative to GDP requires solving for the whole portfolio. The cost illustration helps judge the scale of the management charge, but we do not yet have an independent estimate of its marginal cost.

Changes in relative returns can help. Holding the household's valuation of future payoffs and the other rates fixed, we have
\begin{equation*}
\frac{\partial\log(s_{t+1}/D^P_{t+1})}{\partial R^s_{t+1}}
=\frac{\eta^D}{R^e_{t+1}p^s_t},
\qquad
\frac{\partial\log(s_{t+1}/D^P_{t+1})}{\partial R^P_{t+1}}
=-\frac{\eta^D}{R^e_{t+1}p^P_t}.
\end{equation*}
For a given substitution elasticity, a higher management charge makes holdings less sensitive to stablecoin remuneration. Even if stablecoins pay no interest, changes in deposit rates can reveal how readily households substitute between the two. With stablecoin remuneration fixed, deposit-rate variation alone does not separate the charge from the service weight. Changes in the management charge or in the household's valuation of future payoffs could help. In the meantime, we vary $\vartheta_s$ and choose the charge to keep adoption at 1\% of annual GDP (Table~\ref{tab:adoption-sensitivity}).

\section{Quantitative results} \label{s:results}
We compare an economy without stablecoins (\textsc{None}) with two economies in which issuers back stablecoins with payment deposits and government bonds. In the economy with unremunerated stablecoins (\textsc{Unrem}), they pay a gross nominal return of one. In the economy with remunerated stablecoins (\textsc{Rem}), issuers choose the return. Unless stated otherwise, 60\% of backing is in deposits and the management charge is fully rebated. We measure adoption as the stock of stablecoins relative to annual GDP.

With a common quarterly management charge of 6\%, adoption is 0.95\% in \textsc{Unrem} and 1.10\% in \textsc{Rem}. We use this comparison to see how remuneration affects holdings. To compare the contracts at the same market size, we set the charge to 5.93\% in \textsc{Unrem} and 6.14\% in \textsc{Rem}, which gives 1\% adoption in each.

Except for the payment-needs experiment below, impulse responses and second moments are computed from a first-order approximation around each economy's own deterministic steady state, with common innovations across economies. Household welfare is computed separately from a second-order approximation.

%%%%%
\subsection{Payment needs, bank capital, and the elasticity of money} \label{s:results:capital}
We compare the response of payment liquidity to two shocks. An increase in payment needs raises the demand for payment liquidity, while a loss of bank capital impairs the banks that issue payment deposits.

\subsubsection{An increase in payment needs}
We raise the payment liquidity needed for a given purchase. We use the payment-needs shock $z_t$ of Section~\ref{shocks}, with $\rho_z=0.8$ and a one-off innovation of 0.001. At a given level of purchases and savings, households need about 0.1\% more payment liquidity on impact. The shock does not favor one means of payment over another. We report the change in $L^{pay}$ as defined in (\ref{payliqagg}) and the cost per unit of effective payment liquidity. The latter is $e^{z_t}P^{pay}_t$, where $P^{pay}_t$ is the unit cost of $L^{pay}$ at prevailing user costs. Thus
\[
e^{z_t}P^{pay}_t=P^L_t\mu^L\left(\frac{e^{-z_t}L^{pay}_{t+1}}{c_t}\right)^{-1/\eta^L}.
\]

\begin{table}[htbp]
\centering
\caption{Responses on impact to an increase in payment needs}
\label{tab:payment-needs}
\vskip 0.5em
\begin{tabular*}{\textwidth}{@{\extracolsep{\fill}}lccc@{}}
\toprule \toprule
Change (\%) & \textsc{None} & \textsc{Unrem} & \textsc{Rem}\\
\midrule
Payment liquidity & 0.151 & 0.108 & 0.108\\
Unit cost of effective payment liquidity & 0.219 & 0.171 & 0.171\\
Unit cost of liquidity services, $P^L$ & 0.224 & 0.173 & 0.173\\
User cost of cash & 0.214 & 0.173 & 0.172\\
User cost of payment deposits & 0.219 & 0.191 & 0.194\\
User cost of stablecoins & --- & 0.123 & 0.129\\
User cost of savings deposits & 0.238 & 0.176 & 0.176\\
Savings deposits & $-0.184$ & $-0.052$ & $-0.052$\\
Consumption & $-0.019$ & $-0.014$ & $-0.014$\\
\midrule
\multicolumn{4}{l}{\textit{With lower bank net worth}}\\
Payment liquidity & 0.150 & 0.108 & 0.108\\
Unit cost of effective payment liquidity & 0.217 & 0.171 & 0.170\\
\bottomrule
\end{tabular*}
\vskip 1em
\begin{minipage}{\textwidth}
\footnotesize
\textit{Note}: Matched 1\% adoption, 60\% deposit backing. We recover user costs from the household first-order conditions at the simulated balances. The user costs of cash, payment deposits, and stablecoins are measured per unit of effective payment liquidity, as is the unit cost in the second row. We compare paths with and without the payment-needs shock, holding the preceding history fixed. We use a pruned third-order approximation so that the response can depend on the state of the economy. The payment-needs shock has zero variance in the calibration. In the lower panel an adverse banker-survival innovation of 0.025 one quarter earlier leaves bank net worth about 6\% below its steady state when the payment-needs shock arrives.
\end{minipage}
\end{table}

Households increase payment liquidity by less with stablecoins, yet its unit cost rises less. Without stablecoins, savings services become more expensive relative to payments, so households draw down savings deposits by 0.18\%. With stablecoins, the two costs rise by almost the same amount and savings deposits fall by only 0.05\%. This helps explain the smaller shift into payments. The cost of supporting consumption rises less and households cut consumption by less.

Stablecoins account for about 41\% of the increase in payment liquidity on impact, using the marginal contributions in (\ref{payliqresponsepct}). The share falls to 15--17\% after one quarter and to 5--9\% after four and eight quarters, when the unit cost of effective payment liquidity rises by the same amount in all three economies. The impact share changes little when bank net worth is lower. The result is similar with half the shock size. Bank net worth limits lending to firms, but banks can also issue deposits against liquid assets, so we find little evidence that stablecoins offer greater protection when bank net worth is lower. The comparison is local, with the bank incentive constraint binding throughout. It does not capture a banking crisis.

\subsubsection{A loss of bank capital}
\begin{figure}[!htbp]
\centering
\caption{Impulse responses to an adverse capital-quality shock}
\begin{minipage}{\textwidth}
    \centering
    \includegraphics[width=\textwidth]{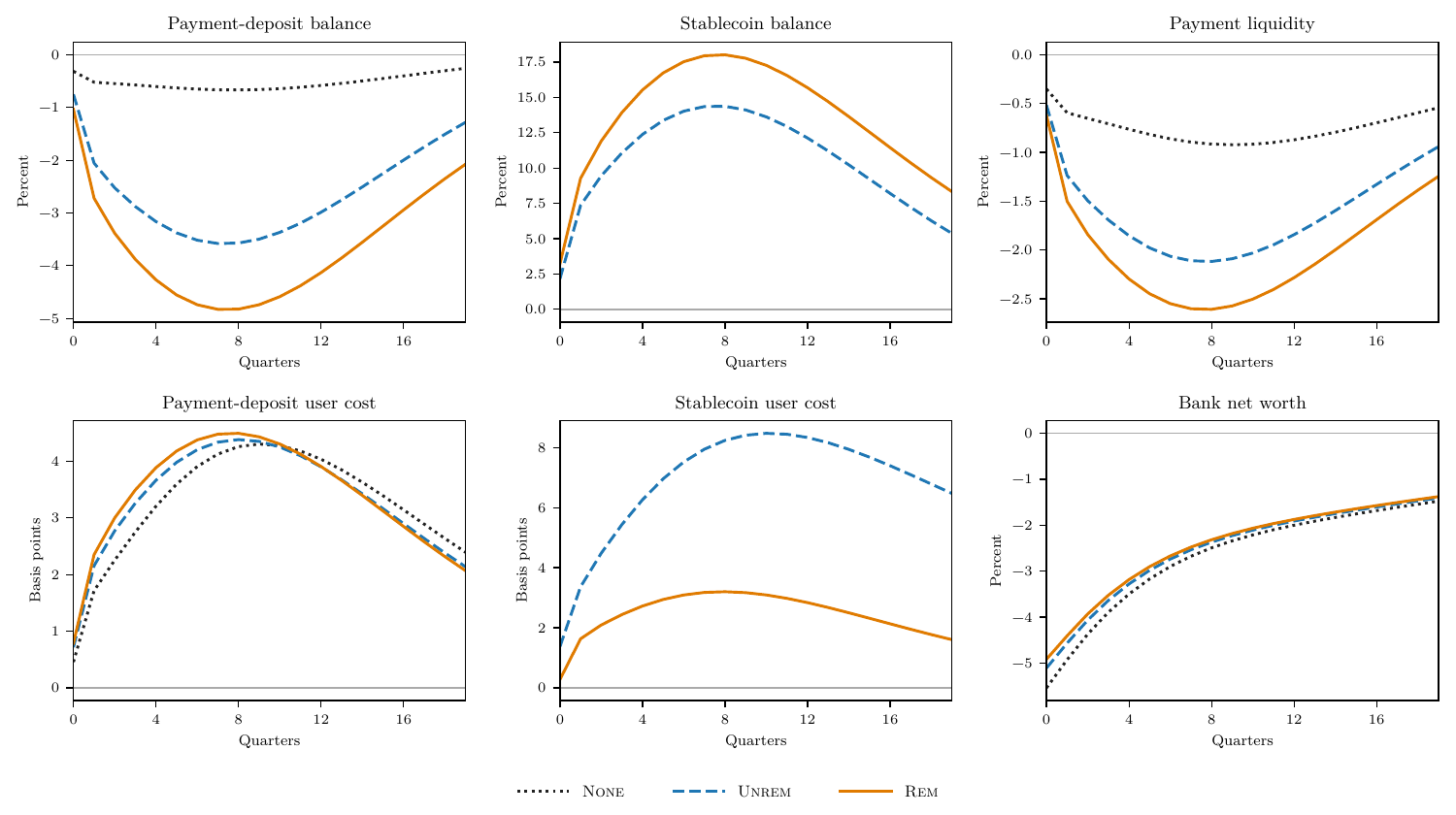}
\end{minipage}
\vskip 1em
\begin{minipage}{\textwidth}
    \footnotesize
    \textit{Note}: This figure shows the impulse responses to a 0.5\% adverse capital-quality innovation. Balances and payment liquidity are percentage deviations from each economy's own steady state. User costs are basis-point deviations from steady state, without annualization. The horizontal axis shows quarters since impact. The stablecoin economies use a common management charge and 60\% deposit backing.
\end{minipage}
\label{f:irf_capital}
\end{figure}

An adverse capital-quality shock reduces bank net worth and bank lending to firms. It also affects production directly. Stablecoin balances expand as payment deposits retreat, and the expansion is larger under remuneration. Figure \ref{f:irf_capital} separates balances, the payment liquidity produced by those balances, and their user costs. The user cost of payment deposits rises by similar amounts in all three economies. In \textsc{Unrem}, the stablecoin user cost rises by more in basis points but by less proportionally, because the fixed management charge makes its initial cost much higher. At quarter eight the increases are 1.18\% for stablecoins and 4.17\% for payment deposits. With remuneration, the issuer raises the stablecoin rate as the return on its backing increases. This limits the rise in the user cost of stablecoins and encourages households to hold more of them.

On impact, payment liquidity falls by 0.35\% in \textsc{None}, 0.52\% in \textsc{Unrem} and 0.62\% in \textsc{Rem}. We compare the economies eight quarters after impact, when the loss peaks in the stablecoin economies. In \textsc{None} it peaks one quarter later. At eight quarters, stablecoins replace just 5.3\% of the lost cash and payment-deposit balances in \textsc{Unrem} and 6.0\% in \textsc{Rem}. They replace 35.5\% and 38.9\% of the lost payment liquidity, respectively. A euro of stablecoins contributes more to payment liquidity at the margin than a euro of payment deposits. At an interior solution, $\mathcal M_s/\mathcal M_P=p^s/p^P$. The management charge accounts for most of $p^s$, so matching adoption alone does not establish the size of the offset. Replacing more than a third depends on the calibration: with a service weight of 0.50, replacement in \textsc{Unrem} falls to 31\% (Table~\ref{tab:adoption-sensitivity}).

The loss from cash and payment deposits is larger with stablecoins. Even after allowing for the offset, payment liquidity falls by 2.12\% in \textsc{Unrem} and 2.61\% in \textsc{Rem}, compared with 0.91\% in \textsc{None}. The same ranking holds eight quarters after monetary tightening. In these experiments, stablecoins provide gross replacement but do not pass the net resilience test (\ref{resiliencetest}). The capital shock changes both demand and supply, so these losses measure the contraction in equilibrium payment liquidity.

In Table~\ref{tab:fixed-debt-accommodation}, we hold the real stock of bonds outside the central bank fixed over time at each economy's own steady-state level. The steady-state reserve rate can differ across economies, and the labor tax balances the budget and adjusts to keep bonds fixed.\footnote{
We set initial reserves to the same level in all three economies to compare how banks and issuers reallocate bonds from a common starting stock of reserves. After the shock we retain the spending, capital-tax, reserve-rate, and reserve-quantity rules, with the monetary rule centered on each economy's own output. At the common management charge, adoption is 0.88\% in \textsc{Unrem} and 1.03\% in \textsc{Rem}.
} Other investors hold a fixed share of bonds, so every additional bond held by issuers comes from banks. Stablecoins replace 36--40\% of the payment liquidity lost from cash and payment deposits. On impact, payment liquidity falls by 0.37\% in \textsc{None}, 0.69\% in \textsc{Unrem} and 0.86\% in \textsc{Rem}. Eight quarters later it falls by 1.79\% under \textsc{Unrem} and 2.18\% under \textsc{Rem}, compared with 0.82\% in \textsc{None}.

\begin{table}[htbp]
\centering
\caption{Gross replacement after an adverse capital-quality shock with a fixed stock of bonds outside the central bank}
\label{tab:fixed-debt-accommodation}
\vskip 0.5em
\resizebox{\textwidth}{!}{
    \begin{threeparttable}
    \begin{tabular}{l*{5}{c}}
    \toprule \toprule
    & \multicolumn{3}{c}{Payment-liquidity response} & \multicolumn{2}{c}{Bond reallocation}\\
    \cmidrule(lr){2-4} \cmidrule(lr){5-6}
    Economy & $L^{pay}$ & $s$ & Gross replacement & $b^s$ & $-b^b$\\
    & (\%) & (\%) & (\%) & (pp of annual GDP) & (pp of annual GDP)\\
    \midrule
    \textsc{None}  & $-0.82$ & $0.00$  & --     & $0.0000$ & $0.0000$\\
    \textsc{Unrem} & $-1.79$ & $13.34$ & $36.2$ & $0.0469$ & $0.0469$\\
    \textsc{Rem}   & $-2.18$ & $16.31$ & $39.6$ & $0.0669$ & $0.0669$\\
    \bottomrule
    \end{tabular}
\end{threeparttable}

}
\vskip 1em
\begin{minipage}{\textwidth}
    \footnotesize
    \textit{Note}: Each economy keeps bonds outside the central bank at its own initial level. The management charge is 6\% and deposit backing is 60\%. Entries are measured eight quarters after impact. $L^{pay}$ and $s$ are percentage deviations from each economy's own steady state. Gross replacement is the stablecoin contribution divided by the loss from cash and payment deposits. $b^s$ and $-b^b$ are changes in issuer and bank bond holdings in percentage points of annual GDP.
\end{minipage}
\end{table}
Eight quarters after the shock, consumption falls by 0.83\% in \textsc{None} and by 0.79\% under either stablecoin contract, so the total liquidity services needed to support consumption fall slightly less with stablecoins. What changes is how households obtain those services. In \textsc{Rem}, the unit cost of payment liquidity rises by 4.16\%, compared with 4.38\% in \textsc{None}. But the cost of savings services rises by only 3.83\%, compared with 4.39\% in \textsc{None}. Savings become cheaper relative to payments.

To quantify the shift, let $\varsigma_T$ be the steady-state share of savings in expenditure on liquidity services. From (\ref{liqserv}) and the household's choice of the least costly mix of services,
\[
 -\widehat L^{pay}_{t+1}=-\widehat c_t
 +\eta^L\varsigma_T\left(\widehat P^{pay}_t-\widehat p^T_t\right).
\]
The unit cost of savings services is $p^T_t/a_T$, which changes by the same percentage as $p^T_t$. The shift toward savings accounts for 1.39 percentage points of the 2.18\% fall in payment liquidity in \textsc{Rem} and 1.00 point of the 1.79\% fall in \textsc{Unrem}. In \textsc{None} the shift is close to zero. The shift toward savings accounts for almost all of the difference from \textsc{None}, so the larger loss of payment liquidity does not by itself indicate greater bank fragility.

Savings become relatively cheaper because the savings rate rises by more. At matched 1\% adoption in the same fixed-debt experiment, the savings rate rises by 20.7 annualized basis points in \textsc{Rem} and 17.7 in \textsc{None}. The benchmark component in (\ref{dynRT}), which follows last quarter's reserve rate, rises by 3.5 basis points more in \textsc{Rem}, while the bank-chosen component offsets about half a basis point. The household's shadow return $R^e$ rises by only 0.8 basis points more. The stronger response of the reserve rate thus matters for this comparison.

To see how much this matters, we add policy innovations each quarter so that the reserve rate follows the same percentage change from its own steady state as in \textsc{None}. At the common management charge in Table~\ref{tab:fixed-debt-accommodation}, the loss after eight quarters falls from 1.79\% to 1.55\% in \textsc{Unrem} and from 2.18\% to 1.80\% in \textsc{Rem}. The stronger policy response explains part of the difference, but the loss still exceeds the 0.82\% in \textsc{None}.\footnote{
Matching the rate level instead gives almost identical responses if we also impose the common level on the path without the capital shock. Otherwise the comparison includes a change in the starting policy stance.
} At matched adoption we also remove the direct link between savings rates and the lagged reserve rate. The loss in \textsc{Rem} changes by less than 0.01 percentage point. Banks adjust the bank-chosen component, so the original breakdown does not measure the effect of removing indexation.

To test the role of substitution between payment and savings services, we lower $\eta^L$ from 11.9 to 6.\footnote{
We adjust the savings scale and the outer weight to preserve the initial services and their marginal contributions in \textsc{None}, and the two bank competition parameters to preserve deposit rates there. With an elasticity of 6, the six pass-through moments of Section~\ref{s:calibration} are within 0.05 of their targets in \textsc{None} under the baseline fiscal rules. With an elasticity of 2 the liquidity ranking still holds, but four-quarter savings-rate pass-through in \textsc{None} rises to 0.73, against a target of 0.55.
} We then adjust the management charge to give 1\% adoption under each contract. In the fixed-debt experiment, the eighth-quarter loss of payment liquidity is 0.89\% in \textsc{None}, 1.91\% in \textsc{Unrem} and 2.19\% in \textsc{Rem}. The smaller elasticity is offset by a wider gap between the changes in the two unit costs. In \textsc{Rem}, at 1\% adoption, the gap rises from 0.32 to 0.69 percentage points: the cost of payments rises by 4.38\% (4.16\% with the original elasticity) and the cost of savings by 3.69\% (3.84\%). Banks raise the savings rate by an extra 1.1 annualized basis points, almost all through the bank-chosen component.

Backing affects both sides of the bond reallocation described in Section~\ref{s:elasticity}. Lower deposit shares imply a more bond-heavy portfolio, closer to the backing permitted under the Guiding and Establishing National Innovation for U.S. Stablecoins (GENIUS) Act. For a given issue, more deposit backing returns funding to banks and requires fewer bonds. It also adds issuer deposits to bank settlement traffic and ties the issuer's marginal return more closely to the relatively sticky payment-deposit rate. More bond backing means that each bond acquired supports fewer stablecoins. These forces work in opposite directions, so the effect of backing on the elasticity of money need not be monotone. Under the baseline fiscal rules, at 1\% adoption the eighth-quarter net loss of payment liquidity in \textsc{Rem} is 2.62\% with bond-only backing, 2.57\% with 30\% deposit backing and 2.51\% with 60\%. Gross replacement ranges from 38.2\% to 38.7\%. In \textsc{Unrem} the losses are close to 2.15\% throughout. Without stablecoins the loss is 0.91\%.

Evidence from quantities and from prices need not give the same ranking. With 30\% deposit backing and 1\% adoption, the peak increase in the unit cost of liquidity services, $P^L$, falls from 4.7\% without stablecoins to about 4.5\% with either contract after a capital-quality shock. After monetary tightening it falls from 5.4\% to 4.2\%. Households can face a smaller increase in this cost while choosing less payment liquidity because they make greater use of savings services.

We next check how much replacement after a capital-quality shock depends on the assumed usefulness of stablecoins. We vary the service weight $\vartheta_s$ from 0.50 to 0.80 around its baseline value of 0.693. We leave the deposit weight $\mu^D$ and the scale $a_P$ unchanged, so the two weights need not sum to one. This keeps the economy without stablecoins unchanged. For each contract we choose the quarterly management charge to match 1\% adoption in steady state and hold it fixed after the shock. We use the baseline fiscal rules, so debt can adjust.

\begin{table}[htbp]
\centering
\caption{Stablecoin usefulness and management charges at 1\% adoption}
\label{tab:adoption-sensitivity}
\vskip 0.5em
\small
\begin{tabular*}{\textwidth}{@{\extracolsep{\fill}}lcccccccc@{}}
\toprule \toprule
& & & & \multicolumn{4}{c}{After the capital-quality shock} & \\
\cmidrule(lr){5-8}
$\vartheta_s$ & Contract & Charge & $\mathcal M_s/\mathcal M_P$ & Loss & Offset & Replacement & Net loss & Welfare \\
& & (\%) & & (\%) & (\%) & (\%) & (\%) & (\%) \\
\midrule
0.500 & \textsc{Unrem} & 4.07 & 4.81 & 2.41 & 0.76 & 31.3 & 1.66 & 0.199 \\
0.500 & \textsc{Rem} & 4.28 & 4.81 & 3.07 & 1.08 & 35.3 & 1.98 & 0.186 \\
0.600 & \textsc{Unrem} & 5.04 & 5.74 & 2.91 & 0.99 & 34.1 & 1.92 & 0.241 \\
0.600 & \textsc{Rem} & 5.25 & 5.74 & 3.59 & 1.33 & 37.0 & 2.26 & 0.228 \\
0.693 & \textsc{Unrem} & 5.93 & 6.59 & 3.35 & 1.20 & 35.9 & 2.15 & 0.281 \\
0.693 & \textsc{Rem} & 6.14 & 6.59 & 4.06 & 1.55 & 38.2 & 2.51 & 0.268 \\
0.750 & \textsc{Unrem} & 6.47 & 7.11 & 3.62 & 1.33 & 36.8 & 2.29 & 0.306 \\
0.750 & \textsc{Rem} & 6.68 & 7.11 & 4.34 & 1.69 & 38.8 & 2.66 & 0.293 \\
0.800 & \textsc{Unrem} & 6.94 & 7.56 & 3.85 & 1.44 & 37.5 & 2.41 & 0.328 \\
0.800 & \textsc{Rem} & 7.14 & 7.56 & 4.58 & 1.80 & 39.3 & 2.78 & 0.316 \\
\bottomrule
\end{tabular*}
\vskip 1em
\begin{minipage}{\textwidth}
\footnotesize
\textit{Note}: Deposit backing is 60\%. The ratio compares the marginal payment services of a euro of stablecoins with those of a euro of payment deposits in steady state. Eight quarters after the adverse capital-quality shock, the loss from cash and payment deposits and the stablecoin offset are percentages of each economy's initial payment liquidity. Replacement is the offset divided by the loss. The net loss without stablecoins is 0.91\%. Welfare is the consumption-equivalent gain over the economy without stablecoins under the baseline fiscal rules.
\end{minipage}
\end{table}

A more useful stablecoin requires a higher management charge to keep holdings unchanged. It also replaces more of the lost payment liquidity. Under \textsc{Unrem}, raising the service weight from 0.50 to 0.80 increases the offset from 0.76 to 1.44 percentage points. But the loss from cash and payment deposits rises by more, from 2.41 to 3.85 percentage points. In \textsc{Rem}, the required quarterly charge rises from 4.28\% to 7.14\% and the net loss of payment liquidity rises from 1.98\% to 2.78\%. The welfare gain grows with the service weight, yet in every case total payment liquidity falls by more than without stablecoins.

In the fixed-debt experiment, banks release all the additional bonds held by stablecoin issuers because other investors hold a fixed share of debt. As a robustness check, we allow those investors to respond to the bond return relative to the household's shadow return. As an illustration, a 10 basis point increase in the annualized return differential raises desired holdings by about 1\%. Specifically, $b^o=\chi^f b\exp\{40[\log(R^b/R^e)-\log(\bar R^b_0/\bar R^e_0)]\}$, where the reference rates are from the no-stablecoin steady state. As in the fixed-debt comparison, we keep the same initial reserves and allow IOR to differ. We retain the 6\% quarterly management charge and 60\% deposit backing, allowing adoption to adjust.

Eight quarters after the shock, payment liquidity falls by 1.36\% in \textsc{None}, 2.26\% in \textsc{Unrem} and 2.64\% in \textsc{Rem}. The extra losses are 0.91 and 1.29 percentage points, compared with 0.98 and 1.36 points with a fixed outside share. Other investors sell bonds in all three economies. Banks absorb all the sales in \textsc{None}, but buy less with stablecoins. Issuers buy the rest, worth 0.048 and 0.069 percentage points of annual GDP in \textsc{Unrem} and \textsc{Rem}.

%%%%%
\subsection{Monetary-policy transmission} \label{s:results:mp}
\begin{figure}[!htbp]
\centering
\caption{Impulse responses to a contractionary monetary-policy shock}
\begin{minipage}{\textwidth}
    \centering
    \includegraphics[width=\textwidth]{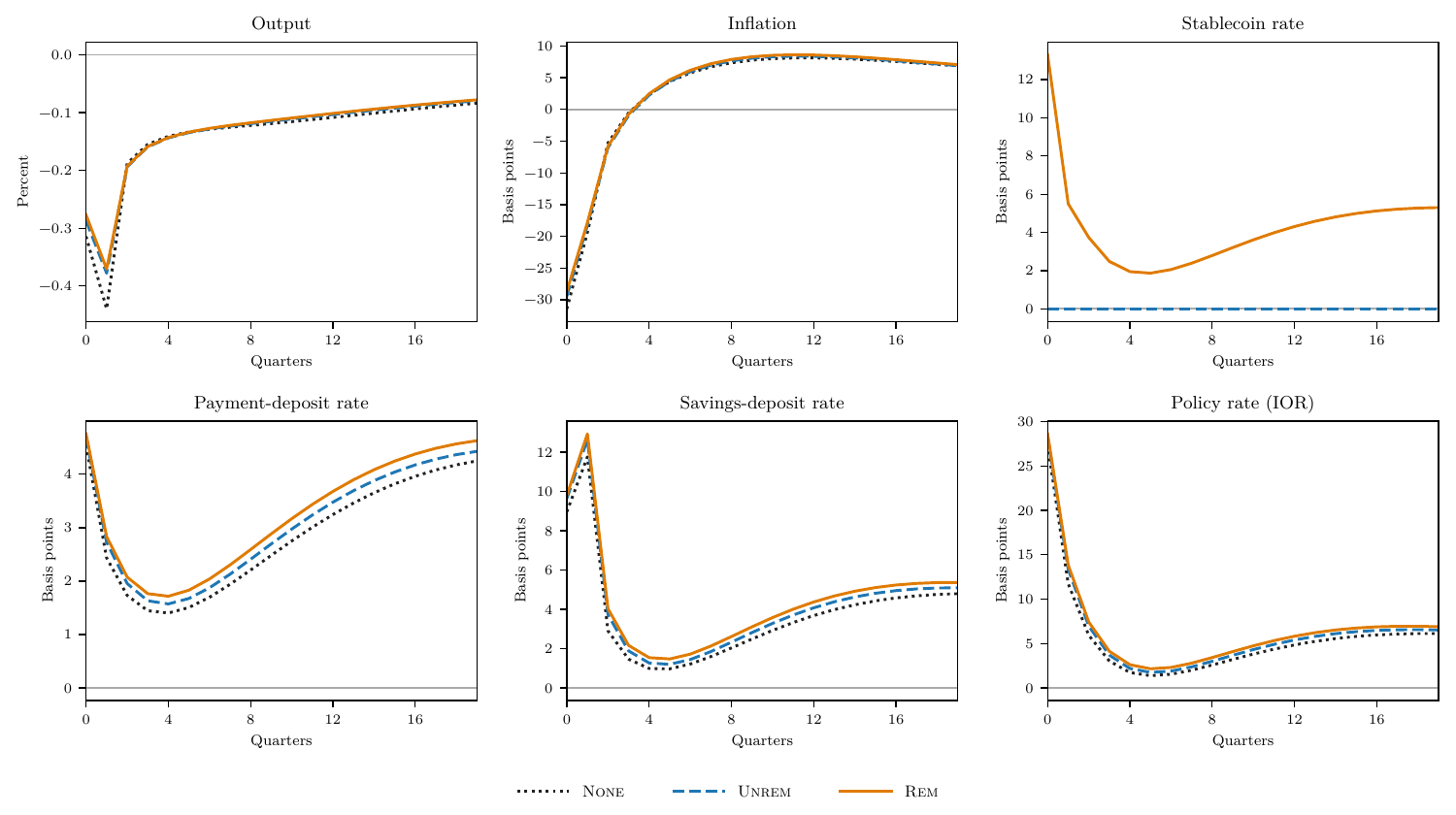}
\end{minipage}
\vskip 1em
\begin{minipage}{\textwidth}
    \footnotesize
    \textit{Note}: This figure shows the impulse responses to a 10-basis-point quarterly innovation to the interest rate on reserves, $R^r$ (40 basis points annualized). The policy rate rises by less on impact because the rule responds to the fall in inflation and output. The innovation and 20-quarter horizon are common across economies. Interest rates and inflation are annualized basis-point deviations from steady state. Output is a percentage deviation from steady state. The horizontal axis shows quarters since impact. The stablecoin economies use a common management charge and 60\% deposit backing.
\end{minipage}
\label{f:irf_mp}
\end{figure}

Households compare each promised return with the return $R^e$ that compensates them for giving up consumption today. A higher deposit rate need not reduce the user cost of deposits if $R^e$ rises too. Figure \ref{f:irf_mp} shows the responses to an increase in the interest rate on reserves, $R^r$, under a common management charge. Payment-deposit rates adjust slowly and savings-deposit rates more quickly. Stablecoin entry changes the paths of both deposit rates only modestly.

A remunerated stablecoin rate tracks the return on the issuer's backing portfolio. With bond-only backing, the impact pass-through from IOR to the remunerated stablecoin rate is 0.90 at 1\% adoption. It falls to 0.68 with 30\% deposit backing and 0.46 with 60\%, as the relatively sticky payment-deposit rate accounts for more of the issuer's return. Output and inflation fall less on impact in both stablecoin economies, especially under remuneration. A more responsive rate on one instrument does not imply stronger transmission to aggregate demand. All economies receive the same innovation to the rule, and the reserve rate rises slightly more on impact with stablecoins. Inflation subsequently rises above its steady state in all three economies. At matched adoption, the initial fall in output is 8.9\% smaller in \textsc{Unrem} and 11.2\% smaller in \textsc{Rem} than in \textsc{None}. The fall in inflation is 6.5\% and 8.3\% smaller, respectively.

Stablecoin entry also narrows the local determinacy region. Holding $\theta_y=0.125$ and deposit backing at 60\%, we vary the response to inflation. At 1\% adoption, the minimum inflation coefficient rises from about 0.333 in \textsc{None} to 0.449 in \textsc{Unrem} and 0.485 in \textsc{Rem}. A coefficient of 0.4 would suffice without stablecoins but not with either contract. The baseline coefficient of 1.5 gives a unique local equilibrium in all three economies.\footnote{
At 0.4\% adoption, the thresholds are 0.396 in \textsc{Unrem} and 0.413 in \textsc{Rem}. These thresholds describe the joint equilibrium under the stated fiscal and monetary rules. The impulse responses alone do not explain why the boundary shifts.
}

%%%%%
\subsection{Bank balance sheets} \label{s:results:banks}
Stablecoins compete with banks for payment deposits, so their entry changes bank balance sheets even in steady state. Table \ref{tab:twodep-bank-incidence} compares the steady states of the three economies at matched adoption of 1\% of annual GDP, with 60\% deposit backing. Stablecoin competition reduces profit from deposit taking by about 9.4\%. The payment-deposit franchise shrinks, but banks are not simply smaller or less capitalized. Savings deposits replace most of the lost payment-deposit funding, and total deposit funding changes little. Productive assets and bank net worth both rise by about 1\%, with steady-state leverage fixed by the financial contract. The unit cost of liquidity services, $P^L$, falls from 0.0835 to 0.0806 under both contracts.

\begin{table}[htbp]
\centering
\caption{Bank incidence at matched stablecoin adoption}
\label{tab:twodep-bank-incidence}
\vskip 0.5em
\resizebox{\textwidth}{!}{
    \begin{threeparttable}
    \begin{tabular}{l*{4}{c}}
    \toprule \toprule
    \multicolumn{1}{c}{Outcome} & \multicolumn{1}{c}{Unit} & \textsc{None} & \textsc{Unrem} & \textsc{Rem}\\
    \midrule
    Reserve rate & Annual \% & $2.905$ & $2.905$ & $2.905$\\
    Government bond rate & Annual \% & $3.366$ & $3.333$ & $3.333$\\
    Payment-deposit rate & Annual \% & $-0.276$ & $-0.227$ & $-0.227$\\
    Savings-deposit rate & Annual \% & $1.343$ & $1.479$ & $1.479$\\
    Payment-deposit spread & Annual bp & $323.30$ & $318.15$ & $318.15$\\
    Savings-deposit spread & Annual bp & $158.30$ & $144.74$ & $144.74$\\
    Profit from deposit taking & Real level & $0.03287$ & $0.02979$ & $0.02979$\\
    Payment-deposit funding, $D^P+n^s+n^f$ & Real level & $2.3623$ & $1.9516$ & $1.9516$\\
    Savings-deposit funding, $D^T$ & Real level & $1.7831$ & $2.1680$ & $2.1680$\\
    Total deposit funding, $D$ & Real level & $4.1453$ & $4.1195$ & $4.1195$\\
    Productive assets, $qk$ & Real level & $4.7705$ & $4.8181$ & $4.8181$\\
    Bank net worth, $N$ & Real level & $1.1926$ & $1.2045$ & $1.2045$\\
    Productive-asset leverage, $qk/N$ & Ratio & $4.000$ & $4.000$ & $4.000$\\
    Reserves, $r$ & Real level & $0.2339$ & $0.1916$ & $0.1916$\\
    Bank government-bond holdings, $b^b$ & Real level & $0.3328$ & $0.3137$ & $0.3137$\\
    \bottomrule
    \end{tabular}
\end{threeparttable}

}
\vskip 1em
\begin{minipage}{\textwidth}
    \footnotesize
    \textit{Note}: \textsc{Unrem} and \textsc{Rem} have a stablecoin stock of 1\% of annual GDP and place 60\% of issuer assets in bank payment deposits. The management charge is adjusted separately in the two stablecoin economies. The two contracts give the same steady state: the higher charge under remuneration offsets the interest it pays, so households face the same user cost of stablecoins. The reserve and bond rates are annualized log rates. Deposit rates are $100[(R^j)^4-1]$. The annual spread over deposit rate $j\in\{P,T\}$ is $10{,}000[(R^r/R^j)^4-1]$. Payment-deposit funding comprises the payment deposits of households, firms, and stablecoin issuers. Profit from deposit taking is the retail margin on payment and savings deposits. It excludes the rest of the bank's franchise value. Entries are deterministic steady-state values in real model units.
\end{minipage}
\end{table}

%%%%%
\subsection{Volatility and welfare} \label{s:results:welfare}
Stablecoin entry affects household welfare in two ways: it changes the steady state and the size of fluctuations around it. Table \ref{tab:volatility-welfare} compares each stablecoin economy with the economy without stablecoins at matched adoption of 1\% of annual GDP, with 60\% deposit backing. All the shocks described in Section \ref{s:calibration} are active. Output, consumption, and bank net worth are less volatile with stablecoins, but inflation is more volatile. After a positive productivity shock, hours fall further with stablecoins. Output rises less, but wages fall further. After an adverse capital-quality shock, hours fall less with stablecoins. This cushions the decline in output and keeps wages higher. In both cases the change in wages is consistent with a larger response of inflation. In \textsc{Rem}, productivity and capital-quality shocks account for 7.0 and 9.6 percentage points, respectively, of the 17.3\% increase in inflation variance relative to \textsc{None}. Monetary-policy shocks contribute little to the change.

In the baseline, stablecoin entry raises household welfare. We compare expected lifetime utility starting from each economy's own non-stochastic steady state and allowing for future shocks. At matched adoption, with the management charge returned in full, the gains are equivalent to a permanent increase in consumption of 0.281\% in \textsc{Unrem} and 0.268\% in \textsc{Rem}. Fluctuations reduce both gains.\footnote{
These welfare numbers omit runs, default, cyber risk, and other forms of bank or stablecoin fragility. They describe the model in normal times and are not a complete normative comparison of monetary architectures.
} Households can gain even though payment liquidity falls further after a shock. They can meet part of their liquidity needs with savings deposits, and the cost of liquidity is lower in steady state. Competition from stablecoins may also help. Banks offer higher rates on both types of deposits relative to the reserve rate and earn less from deposit taking. The comparison does not isolate the contribution of competition to welfare. It compares established economies with different capital stocks, debt, and taxes, and leaves out the transition to stablecoin use.

\begin{table}[htbp]
\centering
\caption{Volatility and welfare at matched stablecoin adoption}
\label{tab:volatility-welfare}
\vskip 0.5em
\begin{threeparttable}
    \begin{tabular}{l*{2}{c}}
    \toprule \toprule
    \multicolumn{1}{c}{Outcome} & \textsc{Unrem} & \textsc{Rem}\\
    \midrule
    \multicolumn{3}{l}{\textit{Panel A: variances, \% change relative to the economy without stablecoins}}\\
    Output & $-9.7$ & $-12.4$\\
    Inflation & $+12.7$ & $+17.3$\\
    Consumption & $-6.9$ & $-8.3$\\
    Bank net worth & $-3.1$ & $-5.3$\\
    \midrule
    \multicolumn{3}{l}{\textit{Panel B: welfare, consumption-equivalent \% relative to the economy without stablecoins}}\\
    Steady-state gain (no shocks) & $+0.337$ & $+0.337$\\
    Adjustment for shocks & $-0.056$ & $-0.069$\\
    Overall welfare gain & $+0.281$ & $+0.268$\\
    \bottomrule
    \end{tabular}
\end{threeparttable}

\vskip 1em
\begin{minipage}{\textwidth}
    \footnotesize
    \textit{Note}: Variances are computed from the first-order approximation and refer to levels. The steady-state gain and the adjustment for shocks correspond to the deterministic and stochastic components of conditional welfare, respectively. Overall welfare is computed at second order, starting from the no-shock steady state and allowing future shocks. Welfare changes are relative to the economy without stablecoins. The adjustment for shocks is only approximately additive in consumption-equivalent terms.
\end{minipage}
\end{table}

The gain depends on how much of the management charge pays for resources. We hold the quarterly charge at 6\% and let adoption respond. Adoption varies by less than 0.01 percentage point within each contract. With a full rebate, the overall gains are 0.268\% in \textsc{Unrem} and 0.292\% in \textsc{Rem}. Even when half the charge pays for resources, households gain overall under both contracts (0.094\% and 0.069\%). If the entire charge pays for resources, the steady-state gains are 0.092\% and 0.096\%, respectively, but allowing for future shocks turns them into losses of 0.082\% and 0.155\%. In \textsc{Rem}, losses already appear when three quarters of the charge pays for resources. At the common charge, the adjustment for shocks relative to \textsc{None} grows from $-0.055$ to $-0.174$ percentage points in \textsc{Unrem} and from $-0.072$ to $-0.251$ in \textsc{Rem}.

We also compare nearby monetary rules at matched adoption with a full rebate. With $\theta_y=0.125$ and $\theta_\pi\in\{1,1.5,2\}$, all three economies favor $\theta_\pi=2$. The gains from stablecoins are 0.305\% and 0.297\%. Allowing $\theta_y$ to take the values 0, 0.125, and 0.25, all three favor $(2,0)$, with gains of 0.302\% and 0.299\%. The output gap is zero in steady state, so changing the coefficients leaves each steady state unchanged.

%%%%%
\subsection{Reserve policy and government borrowing costs} \label{s:results:reserves}
We now ask whether stablecoin entry lowers the cost of financing government debt. Under the baseline fiscal rules, with 1\% adoption and 60\% deposit backing, the annualized bond rate falls from 3.37\% to 3.33\% at a common reserve rate of 2.91\%. The premium over reserves falls by 3.32 basis points. Households hold neither reserves nor government bonds, and in these comparisons other investors hold a fixed share of bonds, so no household Euler equation prices government bonds. The bond rate can differ from both $R^r$ and $R^e$ and is determined instead by the banks' portfolio conditions, (\ref{optr2}) and (\ref{optbb2}). Banks process 16.4\% less settlement traffic with 13.3\% fewer settlement assets, so they have more liquidity per payment. Reserves are more useful than bonds for settlement, but with less pressure on liquidity, banks give up less by holding a bond instead of a euro of reserves. They accept a smaller premium over IOR. But total Treasury debt also falls, from 107.6\% to 102.4\% of annual GDP. The net interest bill falls by 6.82 basis points of GDP, partly because the government owes less. After allowing for lost revenue from cash, the required primary surplus falls by 3.90 basis points of GDP.

To see whether the government would still save if it financed the same debt relative to GDP, we use a separate comparison with 1\% adoption and 30\% deposit backing.\footnote{
We hold the government spending share, inflation target, and capital tax rate fixed. The labor tax balances the budget. We adjust the management charge to match adoption. Both contracts give the same results to the precision shown in Table~\ref{tab:reserve-policy}.
} We consider three reserve policies, summarized in Table~\ref{tab:reserve-policy}. In the first two, the central bank supplies the reserves banks demand at a common IOR, and either the debt held outside the central bank or total Treasury debt is fixed relative to GDP. In the third, total Treasury debt and the central bank's balance sheet are both fixed relative to GDP, and IOR adjusts. The central bank holds only government bonds against cash and reserves, so in steady state its bond holdings equal $r+m^c$ and total Treasury debt equals $b+r+m^c$. On consolidation, the central bank's bond holdings cancel. In steady state, the government budget (\ref{govbc}) gives the required primary surplus:
\[
\frac{T-g}{y}=
\frac{(R^b/\pi-1)b+(R^r/\pi-1)r}{y}
-\frac{(1-1/\pi)m^c}{y} .
\]
The first term is net interest on bonds and reserves, and the second is seigniorage. At positive inflation, less cash means less revenue from issuing money.

To compare yields on the same stock of bonds available to private investors relative to GDP, we first hold $b/(4y)$ and IOR fixed. With stablecoins, the central bank holds fewer bonds, so total Treasury debt is 2.94 percentage points of annual GDP lower. The bond rate is 3.57 basis points lower, and net interest falls by 4.34 basis points of GDP, partly because the government owes less. After accounting for cash, the required primary surplus falls by 1.33 basis points of GDP.

\begin{table}[htbp]
\centering
\caption{Reserve policy and government financing costs}
\label{tab:reserve-policy}
\small
\begin{tabular*}{\textwidth}{@{\extracolsep{\fill}}lrrrrr@{}}
\toprule \toprule
Policy & IOR & Spread & Bond rate & Interest & Surplus \\
\midrule
Fixed debt outside the central bank/GDP & 0.00 & $-3.57$ & $-3.57$ & $-4.34$ & $-1.33$ \\
Fixed total debt/GDP & 0.00 & $-3.49$ & $-3.49$ & $-0.19$ & $+2.88$ \\
Fixed central bank assets/GDP & $+45.77$ & $-24.10$ & $+21.68$ & $+24.88$ & $+29.23$ \\
\bottomrule
\end{tabular*}
\par\smallskip
\begin{minipage}{\textwidth}
\footnotesize
\textit{Note}: Changes from \textsc{None}. Rates and the bond spread over IOR are in annualized log basis points. Interest and surplus are changes in net interest and the required primary surplus, in basis points of GDP. The latter includes the loss of seigniorage. The first two rows hold IOR fixed. The last row holds total Treasury debt relative to GDP fixed and lets IOR adjust.
\end{minipage}
\end{table}

A natural benchmark is to hold total Treasury debt relative to GDP and IOR fixed across economies. This lets us compare the cost of financing the same debt burden at the same policy rate while the central bank supplies the reserves banks demand at that rate. With stablecoins, households hold less cash and banks demand fewer reserves, so the central bank holds a smaller share of Treasury debt. The bond rate is 3.49 basis points lower with stablecoins. Even counting issuer deposits, banks process 17.5\% less settlement traffic with 14.2\% fewer settlement assets. They thus have more liquidity per payment.

The government saves only 0.19 basis points of GDP on interest. Bonds held outside the central bank rise by 3.20 percentage points of annual GDP.\footnote{
Other investors hold 2.80 percentage points of annual GDP more, issuers 0.70 points more, and banks 0.30 points less.
} Cash falls by 1.54 percentage points of annual GDP and reserves by 1.66 points. The loss of seigniorage alone is 3.07 basis points of GDP, so the required primary surplus rises by 2.88 basis points of GDP. We can separate the effect of the lower rate from that of the change in the mix of liabilities. Subscripts 0 and 1 denote the economies without and with stablecoins. With total Treasury debt relative to GDP and IOR fixed, the change in the primary surplus relative to GDP is
\[
\frac{b_1}{y_1}\,\frac{\Delta R^b}{\pi}
-\frac{R^b_0-1}{\pi}\,\Delta\frac{m^c}{y}
-\frac{R^b_0-R^r}{\pi}\,\Delta\frac{r}{y} .
\]
The lower yield saves 3.07 basis points of GDP on the new bond stock, coincidentally the same amount as the lost seigniorage. At the original rates, replacing cash with bonds costs 5.19 basis points, including lost seigniorage. Replacing reserves with bonds costs another 0.76. The labor tax rate rises by 0.05 percentage points. The shift away from cash depends in part on how readily households substitute savings for payments.

Suppose instead that the central bank keeps its assets fixed relative to GDP and does not accommodate the lower demand for reserves. With total Treasury debt also fixed relative to GDP, both $b$ and $r+m^c$ are unchanged relative to GDP, so the lower cash share with stablecoins means a higher reserve share. To induce banks to hold more reserves despite processing fewer payments, IOR must be 45.77 basis points higher. This more than offsets the 24.10 basis point reduction in the bond spread, leaving the bond rate 21.68 basis points higher. The required primary surplus rises by 29.23 basis points of GDP. The size of this effect depends on the 2.19 percentage point difference in cash holdings relative to annual GDP. Cash holdings are high in our calibration and households readily substitute savings services for payment liquidity.

The last two results depend on how much cash falls. Cash falls mainly because payment liquidity falls. In the fixed-total-debt comparison, payment services become cheaper, but savings services become cheaper still, and households shift toward savings. Of the 10.2 log points by which cash falls, 9.1 reflect the fall in payment liquidity and only 1.1 reflect substitution away from cash within payments. With initial cash holdings of 11.51\% of annual GDP, the required surplus still rises, by 2.07 to 3.22 basis points of GDP.\footnote{
In this separate comparison, initial cash holdings are 15.43\% of annual GDP, slightly higher than in Table~\ref{tab:calibration}. We lower the cash weight to bring them to 11.51\%. With the other parameters unchanged, cash falls by 1.21 percentage points of annual GDP and the required surplus rises by 2.07 basis points of GDP. This calibration raises the initial payment share of household deposits from 56\% to 66\%. If we restore the initial deposit mix and rates by adjusting the outer weight and bank switching parameters, the surplus rises by 3.22 basis points and the fit of savings-rate pass-through deteriorates.
} Even in the calibration that restores the initial deposit mix, a less useful stablecoin ($\vartheta_s=0.15$) with a management charge of about 1\% in \textsc{Rem} and 0.6\% in \textsc{Unrem} displaces mainly payment deposits. They fall by 2.64 percentage points of annual GDP, against just 0.17 for cash. But settlement traffic now falls by only 2.6\% against a 2.2\% fall in settlement assets. The bond rate falls by just 0.21 basis points and the required surplus rises by 0.38 basis points of GDP.

\section{Conclusion} \label{s:conclusion}
The elasticity of money is not determined by the identity of the issuer. Banks can make loans and issue deposits, but their ability to do so depends on net worth, leverage, and lending opportunities. Stablecoin issuers must acquire backing assets, but they can expand without new government borrowing. When bank capital falls and other investors hold a fixed share of a fixed bond stock, issuers buy bonds from banks. When other investors respond to yields, they sell bonds to both banks and issuers. Conversely, new borrowing need not support stablecoin issuance if other investors buy the bonds or households do not want the extra stablecoins. The relevant object is the response of payment liquidity after households, banks, issuers, and policy have adjusted.

In our calibration, stablecoins replace more than a third of the payment liquidity lost from cash and payment deposits after a capital-quality shock. Yet total payment liquidity falls by a larger percentage from its own steady state than without stablecoins. Gross replacement by stablecoins does not imply net resilience of the monetary system. The cost of savings services rises less than the cost of payments, so households rely more on savings deposits to support consumption. When payment needs rise, households hold less additional payment liquidity on impact with stablecoins, but its cost rises less and consumption falls less.

Stablecoins still affect other margins. Backing rules affect both issuers and banks. Deposit backing returns funding to banks but also adds to their settlement traffic, and savings deposits replace most of the payment-deposit funding that banks lose. Deposit backing also makes the rate on remunerated stablecoins less responsive to monetary policy. With either contract, output and inflation fall less on impact after a tightening, even though inflation is more volatile over the business cycle. The bond reallocation also changes the settlement assets of banks and can affect the cost of government debt. The government bond rate falls at a common reserve rate, but with total Treasury debt fixed relative to GDP the government needs a larger primary surplus. Replacing cash and reserves with bonds costs more than the lower yield saves. The welfare effects are modest. In the baseline, the gain from the better steady-state allocation more than offsets the reduction once future shocks are taken into account. Households gain if much of the management charge returns to them as profits, but can lose when the resource share is high.

These results suggest assessing stablecoins by their net effect on payment liquidity, and evaluating backing rules together with their effects on bank funding, settlement assets, and monetary transmission. The growth of stablecoin balances alone tells us little about how well the system accommodates payments. We abstract from bank failures and runs. Narrow backing could protect households against losses and interruptions to payments in a banking crisis, and our welfare comparisons omit that potential benefit. In the baseline, however, issuers hold 60\% of their backing at banks and remain exposed to bank distress.

%%%%%%%%%%%%%%%%%%%%%%%%%%%%%%%%%%%%%%%%%%%
\newpage

% References are limited to cited works.
\bibliographystyle{apalike}
\bibliography{bibliography/references}

\begin{thebibliography}{}

\bibitem[Abad et~al., 2025]{Abad2025}
Abad, J., Nu{\~n}o, G., and Thomas, C. (2025).
\newblock {CBDC and the Operational Framework of Monetary Policy}.
\newblock {\em Journal of Monetary Economics}, 151:103762.

\bibitem[Altavilla et~al., 2026]{Altavilla2026}
Altavilla, C., Boucinha, M., Burlon, L., Adalid, R., Fortes, R., and Maruhn, F.
  (2026).
\newblock {Stablecoins and Monetary Policy Transmission}.
\newblock Working Paper Series 3199, European Central Bank.

\bibitem[Anderson et~al., 1992]{Anderson1992}
Anderson, S.~P., {de Palma}, A., and Thisse, J.-F. (1992).
\newblock {\em {Discrete Choice Theory of Product Differentiation}}.
\newblock MIT Press.

\bibitem[Angeletos et~al., 2023]{Angeletos2023}
Angeletos, G.-M., Collard, F., and Dellas, H. (2023).
\newblock {Public Debt as Private Liquidity: Optimal Policy}.
\newblock {\em Journal of Political Economy}, 131(11):3233--3264.

\bibitem[{Bank for International Settlements}, 2025]{BIS2025NextGeneration}
{Bank for International Settlements} (2025).
\newblock The next-generation monetary and financial system.
\newblock In {\em {BIS} Annual Economic Report 2025}, chapter~3. Bank for
  International Settlements.

\bibitem[Benigno and Hofmann, 2026]{Benigno2026}
Benigno, G. and Hofmann, B. (2026).
\newblock {Stablecoin 101: A Sectoral Analysis across Regulatory Regimes}.
\newblock BIS Papers 179, Bank for International Settlements.

\bibitem[Berry, 1994]{Berry1994}
Berry, S.~T. (1994).
\newblock {Estimating Discrete-Choice Models of Product Differentiation}.
\newblock {\em RAND Journal of Economics}, 25(2):242--262.

\bibitem[Bidder et~al., 2025]{Bidder2025}
Bidder, R., Jackson, T., and Rottner, M. (2025).
\newblock {CBDC and Banks: Disintermediating Fast and Slow}.
\newblock Working paper.

\bibitem[Burlon et~al., 2024]{Burlon2024}
Burlon, L., Mu{\~n}oz, M.~A., and Smets, F. (2024).
\newblock {The Optimal Quantity of CBDC in a Bank-Based Economy}.
\newblock {\em American Economic Journal: Macroeconomics}, 16(4):172--217.

\bibitem[Calvo, 1983]{Calvo1983}
Calvo, G.~A. (1983).
\newblock {Staggered prices in a utility-maximizing framework}.
\newblock {\em Journal of Monetary Economics}, 12(3):383--398.

\bibitem[Chen and Filippin, 2025]{Chen2025}
Chen, H. and Filippin, M.~E. (2025).
\newblock {Central Bank Digital Currency: Demand Shocks and Optimal Monetary
  Policy}.
\newblock {\em International Journal of Central Banking}.
\newblock Forthcoming.

\bibitem[Chen and Filippin, 2026]{Chen2024}
Chen, H. and Filippin, M.~E. (2026).
\newblock {Central Bank Digital Currency with Collateral-Constrained Banks}.
\newblock {\em Journal of Money, Credit and Banking}.

\bibitem[Chiu et~al., 2023]{Chiu2023}
Chiu, J., Davoodalhosseini, S.~M., Jiang, J., and Zhu, Y. (2023).
\newblock {Bank Market Power and Central Bank Digital Currency: Theory and
  Quantitative Assessment}.
\newblock {\em Journal of Political Economy}, 131(5):1213--1248.

\bibitem[Christiano et~al., 2005]{Christiano2005}
Christiano, L., Eichenbaum, M., and Evans, C.~L. (2005).
\newblock {Nominal Rigidities and the Dynamic Effects of a Shock to Monetary
  Policy}.
\newblock {\em Journal of Political Economy}, 113(1):1--45.

\bibitem[Coste, 2024]{Coste2024}
Coste, C.-E. (2024).
\newblock {Toss a Stablecoin to Your Banker: Stablecoins' Impact on Banks'
  Balance Sheets and Prudential Ratios}.
\newblock Occasional Paper Series 353, European Central Bank.

\bibitem[C{\'u}rdia and Woodford, 2011]{Curdia2011}
C{\'u}rdia, V. and Woodford, M. (2011).
\newblock {The Central-Bank Balance Sheet as an Instrument of Monetary Policy}.
\newblock {\em Journal of Monetary Economics}, 58(1):54--79.

\bibitem[Dick, 2008]{Dick2008}
Dick, A.~A. (2008).
\newblock {Demand estimation and consumer welfare in the banking industry}.
\newblock {\em Journal of Banking \& Finance}, 32(8):1661--1676.

\bibitem[Drechsler et~al., 2017]{Drechsler2017}
Drechsler, I., Savov, A., and Schnabl, P. (2017).
\newblock {The Deposits Channel of Monetary Policy}.
\newblock {\em Quarterly Journal of Economics}, 132(4):1819--1876.

\bibitem[Drechsler et~al., 2021]{Drechsler2021}
Drechsler, I., Savov, A., and Schnabl, P. (2021).
\newblock {Banking on Deposits: Maturity Transformation without Interest Rate
  Risk}.
\newblock {\em Journal of Finance}, 76(3):1091--1143.

\bibitem[Egan et~al., 2017]{Egan2017}
Egan, M., Hortaçsu, A., and Matvos, G. (2017).
\newblock {Deposit Competition and Financial Fragility: Evidence from the US
  Banking Sector}.
\newblock {\em American Economic Review}, 107(1):169--216.

\bibitem[Eren et~al., 2026]{Eren2026}
Eren, E., Schrimpf, A., and Xia, F.~D. (2026).
\newblock {The Demand for Government Debt}.
\newblock {\em Management Science}.
\newblock Forthcoming.

\bibitem[{Ferrari Minesso} and Siena, 2026]{Ferrari2026}
{Ferrari Minesso}, M. and Siena, D. (2026).
\newblock {Private money and public debt. U.S. Stablecoins and the global safe
  asset channel}.
\newblock Working Paper Series 3174, European Central Bank.

\bibitem[Gerali et~al., 2010]{Gerali2010}
Gerali, A., Neri, S., Sessa, L., and Signoretti, F.~M. (2010).
\newblock {Credit and Banking in a DSGE Model of the Euro Area}.
\newblock {\em Journal of Money, Credit and Banking}, 42(s1):107--141.

\bibitem[Gertler and Karadi, 2011]{Gertler2011}
Gertler, M. and Karadi, P. (2011).
\newblock {A Model of Unconventional Monetary Policy}.
\newblock {\em Journal of Monetary Economics}, 58(1):17--34.

\bibitem[Haddad and Muir, 2021]{Haddad2021}
Haddad, V. and Muir, T. (2021).
\newblock {Do Intermediaries Matter for Aggregate Asset Prices?}
\newblock {\em Journal of Finance}, 76(6):2719--2761.

\bibitem[Hofmann et~al., 2026]{Hofmann2026}
Hofmann, B., Kaldorf, M., and Rottner, M. (2026).
\newblock {The Macroeconomics of Stablecoins}.
\newblock BIS Working Papers 1363, Bank for International Settlements.

\bibitem[Lenel et~al., 2019]{Lenel2019}
Lenel, M., Piazzesi, M., and Schneider, M. (2019).
\newblock {The Short Rate Disconnect in a Monetary Economy}.
\newblock {\em Journal of Monetary Economics}, 106:59--77.

\bibitem[McFadden, 1974]{Mcfadden1974}
McFadden, D. (1974).
\newblock {Conditional Logit Analysis of Qualitative Choice Behavior}.
\newblock In {\em Frontiers in Econometrics}, pages 105--142. Academic Press.

\bibitem[Niepelt, 2024]{Niepelt2024}
Niepelt, D. (2024).
\newblock {Money and Banking with Reserves and CBDC}.
\newblock {\em Journal of Finance}, 79(4):2505--2552.

\bibitem[Paul et~al., 2025]{Paul2025}
Paul, P., Ulate, M., and Wu, J.~C. (2025).
\newblock {A Macroeconomic Model of Central Bank Digital Currency}.
\newblock NBER Working Paper 33968, National Bureau of Economic Research.

\bibitem[Piazzesi et~al., 2022]{Piazzesi2022}
Piazzesi, M., Rogers, C., and Schneider, M. (2022).
\newblock {Money and banking in a New Keynesian model}.
\newblock Working paper, Stanford University.

\bibitem[Train, 2009]{Train2009}
Train, K.~E. (2009).
\newblock {\em {Discrete Choice Methods with Simulation}}.
\newblock Cambridge University Press.

\bibitem[Yun, 1996]{Yun1996}
Yun, T. (1996).
\newblock {Nominal price rigidity, money supply endogeneity, and business
  cycles}.
\newblock {\em Journal of Monetary Economics}, 37(2):345--370.

\end{thebibliography}

%%%%%%%%%%%%%%%%%%%%%%%%%%%%%%%%%%%%%%%%%%%
\newpage
% \appendix
\ifshowappendix
    \clearpage
    \appendix
    % Number tables (B1), (B2), ... within each appendix, as equations are in Appendix A.
    \numberwithin{table}{section}
    \renewcommand{\thetable}{\thesection\arabic{table}}
    % Included by main.tex after the references and the \appendix command.
% Use the app: prefix for appendix labels to avoid clashes with the main text.

% Number equations (A1), (A2), ... within Appendix A.
\numberwithin{equation}{section}
\renewcommand{\theequation}{\thesection\arabic{equation}}

\section{Optimality conditions}\label{app:optimalityconditions}
This appendix derives the optimality conditions of households, stablecoin issuers, and banks. The problems of firms are standard, and their first-order conditions are reported in Section \ref{firms}.

%%%%%%%%%%%%%%%%%%%%%% Hhs
\subsection{Households}\label{app:hhs}
The household maximizes the objective in equation (\ref{objfunch}), subject to its budget and liquidity-service constraints. Let $\lambda^{BC}_t$ and $\lambda^{CIA}_t$ denote the multipliers on the budget and CIA constraints, and $\lambda^{dig}_t$ and $\lambda^{pay}_t$ the multipliers on the digital-money and payment-liquidity aggregator constraints. The notation $\mathcal{C}(x,y;\cdot)$, with each nest's parameters after the semicolon, refers to the CES aggregators specified in equations (\ref{dmagg})--(\ref{liqserv}). Let $\mathcal{C}^z_{i,t}$ denote the partial derivative of nest $z\in\{L,pay,dig\}$ with respect to its $i$-th argument, evaluated at the balances chosen at date $t$. The first-order conditions for the intermediate aggregates $L^{pay}_{t+1}$ and $M^{dig}_{t+1}$ imply, respectively:
\begin{align}
    \lambda^{pay}_t &= \lambda^{CIA}_t \mathcal{C}^L_{1,t}, \\
    \lambda^{dig}_t &= \lambda^{pay}_t \mathcal{C}^{pay}_{2,t}
\end{align}
Using these relations and the real stochastic discount factor, the remaining household optimality conditions can be written as
\begin{align}
    c_t: \qquad & \lambda^{BC}_t = U_c(c_t)-\lambda^{CIA}_t,
    \label{optc} \\
    l_t: \qquad & V_l(l_t) = \lambda^{BC}_t (1-\tau^N_t)w_t, \label{optl} \\
    m^c_{t+1}:\quad &  1 = \mathbb{E}_t\Big[ \Lambda_{t,t+1} \frac{1}{\pi_{t+1}} \Big] + \frac{\lambda^{CIA}_t}{\lambda^{BC}_t} \mathcal{C}^{L}_{1,t}\mathcal{C}^{pay}_{1,t}, \label{optmc}\\
    D^P_{t+1}:\quad & 1 = \mathbb{E}_t \Big[ \Lambda_{t,t+1} \frac{R^P_{t+1}}{\pi_{t+1}} \Big] + a_P \frac{\lambda^{CIA}_t}{\lambda^{BC}_t} \mathcal{C}^{L}_{1,t}\mathcal{C}^{pay}_{2,t}\mathcal{C}^{dig}_{1,t}, \label{optdp}\\
    D^T_{t+1}:\quad & 1 = \mathbb{E}_t \Big[ \Lambda_{t,t+1} \frac{R^T_{t+1}}{\pi_{t+1}} \Big] + a_T \frac{\lambda^{CIA}_t}{\lambda^{BC}_t} \mathcal{C}^{L}_{2,t}, \label{optdt}\\
    s_{t+1}:\quad & 1 + \tau^{cat}_t = \mathbb{E}_t \Big[ \Lambda_{t,t+1} \frac{R^s_{t+1}}{\pi_{t+1}} \Big] + \frac{\lambda^{CIA}_t}{\lambda^{BC}_t}\mathcal{C}^{L}_{1,t}\mathcal{C}^{pay}_{2,t}\mathcal{C}^{dig}_{2,t}. \label{optsh}
\end{align}
The optimality conditions are complemented by feasibility and complementary slackness:
\begin{align*}
    M^{dig}_{t+1} &= \mathcal{C}\left(a_P D^P_{t+1}, s_{t+1};\mu^{D},\vartheta_s,\eta^{D}\right), \\
    L^{pay}_{t+1} &= \mathcal{C}\left(m^c_{t+1}, M^{dig}_{t+1};\mu^{C},\eta^{C}\right), \\
    \lambda^{CIA}_t(\mathcal{C}^L_{t+1} - c_t) &=0, \\
    \mathcal{C}^L_{t+1} - c_t &\geq 0, \qquad \lambda^{CIA}_t \geq 0.
\end{align*}
We consider an interior allocation with positive user costs. The CIA constraint then binds: any slack would allow the household to reduce its monetary balances and their net holding cost while maintaining sufficient liquidity services for consumption.

The household's portfolio allocation can equivalently be represented as an expenditure-minimization problem. Conditional on consumption purchases and taking the user costs in equations (\ref{usercostmc})--(\ref{usercosts}) as given, the household minimizes the expenditure required to provide the liquidity services supporting consumption
\begin{align}
    p^c_t m^c_{t+1} + p^P_t D^P_{t+1} + p^T_t D^T_{t+1} + p^s_t s_{t+1},
\end{align}
by choosing cash, payment deposits, savings deposits, and stablecoins, subject to $\mathcal{C}^L_{t+1} \geq c_t$. Let $\upsilon_t$ denote the multiplier on the liquidity-services constraint. The first-order conditions are:
\begin{align}
    p^c_t &= \upsilon_t \mathcal{C}^{L}_{1,t}\mathcal{C}^{pay}_{1,t}, \\
    p^P_t &= \upsilon_t a_P \mathcal{C}^{L}_{1,t}\mathcal{C}^{pay}_{2,t}\mathcal{C}^{dig}_{1,t}, \\
    p^T_t &= \upsilon_t a_T \mathcal{C}^{L}_{2,t}, \\
    p^s_t &= \upsilon_t \mathcal{C}^{L}_{1,t}\mathcal{C}^{pay}_{2,t}\mathcal{C}^{dig}_{2,t}.
\end{align}
Comparing these conditions with the household asset Euler equations implies
\begin{equation}
    \upsilon_t = \frac{\lambda^{CIA}_t}{\lambda^{BC}_t}. \label{expmult}
\end{equation}
The service technology is homogeneous of degree one. Multiplying each
expenditure first-order condition by its balance and summing gives
\[
    e_t(\mathbf{p}_t,c_t)=\upsilon_t\mathcal{C}^L_{t+1}=\upsilon_t c_t
    =P^L_t c_t,
\]
where the second equality follows from the binding CIA constraint.

\paragraph{Conditional provider choice.}
For each product category $x\in\{P,T,s\}$, let $u^x_{j,t}$ denote provider $j$'s financial user cost, defined in Section \ref{hhs}. Households are subject to idiosyncratic provider-specific tastes, so that a higher rate does not capture the entire market. Following the conditional-logit framework of \textcite{Mcfadden1974} and \textcite{Train2009}, we assume that the utility from holding $x$ at provider $j$ depends on
\begin{equation}
    - \alpha_x u^x_{j,t} + \log \varpi^x_j + \epsilon^x_j, \quad \sum_j \varpi^x_j=1
\end{equation}
where $\alpha_x>0$ governs the responsiveness to user costs; $\varpi^x_j>0$ captures household attachment to provider $j$; and $\epsilon^x_j$ is an idiosyncratic taste shock, independent across providers, that follows a type-I extreme value distribution.\footnote{
In the symmetric equilibrium, attachment weights are equal across providers within each product category.
}
This gives rise to a logit allocation across providers.\footnote{
Similar discrete-choice specifications have been used to model deposit demand by \textcite{Dick2008} and \textcite{Egan2017}.
}

Let $\sigma^x_{j,t}$ denote provider $j$'s share of the total quantity of $x$. An equivalent convex representation of the household's conditional allocation is obtained by minimizing
\begin{equation}
    \sum_j \sigma^x_{j,t} u^x_{j,t}+\frac{1}{\alpha_x} \sum_j \sigma^x_{j,t} \log \left( \frac{\sigma^x_{j,t}}{\varpi^x_j} \right), \label{minproblem}
\end{equation}
with respect to the provider shares $\sigma^x_{j,t}$, subject to $\sum_j \sigma^x_{j,t}=1$ and $\sigma^x_{j,t}\geq0$. The first term in equation (\ref{minproblem}) is the average financial user cost, while the second captures heterogeneity in provider attachment and does not represent a real resource cost. This term represents conditional provider choice and is not added separately to the household's welfare objective.

Substituting the optimal provider share, equation (\ref{providershare}), into the conditional allocation problem gives the minimized user cost of product category $x$, including provider attachment:
\begin{equation}
    \bar{u}^x_t=-\frac{1}{\alpha_x}\log\left[\sum_h\varpi^x_h\exp(-\alpha_xu^x_{h,t})
    \right], \label{categoryusercost}
\end{equation}
Away from equal quotes we assume households use this inclusive cost for category demand. It differs from the average financial cost in the budget by the attachment term. At symmetric quotes the two costs and their first derivatives agree. The inclusive cost's response to provider $j$'s user cost is
\begin{equation}
    \frac{\partial\bar{u}^x_t}{\partial u^x_{j,t}} = \sigma^x_{j,t}. \label{categoryusercostderivative}
\end{equation}
Taking logs of equation (\ref{providershare}) and differentiating with respect to provider $j$'s user cost gives
\begin{equation}
    \frac{\partial \log \sigma^x_{j,t}}{\partial u^x_{j,t}}=-\alpha_x(1-\sigma^x_{j,t}).
    \label{providershareusercost}
\end{equation}
The definition of the provider financial user cost implies
\begin{equation}
    \frac{\partial u^x_{j,t}}{\partial R^x_{j,t+1}} = -P^N_t.\label{providercostratio}
\end{equation}
Combining these derivatives gives the own-rate semi-elasticity in equation (\ref{providershareelasticity}). Combining equations (\ref{categoryusercostderivative}) and (\ref{providercostratio}) gives the response of the category user cost to an individual provider's rate in equation (\ref{providerratecategorycost}).

\paragraph{Category substitution.}
Let $\mathbf{x}_{t+1}=(m^c_{t+1},D^P_{t+1},D^T_{t+1},s_{t+1})'$ denote the vector of monetary balances, with components indexed by $c,P,T,s$. Conditional on consumption purchases, the first-order conditions of the household's expenditure-minimization problem can be written as
\begin{equation}
    p^a_t = \upsilon_t\frac{\partial \mathcal{C}^L_{t+1}}{\partial x_{a,t+1}}, \qquad
    a\in\{c,P,T,s\}, \label{categoryfocs}
\end{equation}
together with the binding CIA constraint condition (\ref{bindingcia}). To derive how the household reallocates its monetary holdings following a change in one category user cost, we differentiate equations (\ref{categoryfocs}) and (\ref{bindingcia}) with respect to category user cost $p^j_t$, holding consumption and the other category user costs fixed. Let $\mathcal{C}^L_{x,t}$ denote the vector of first derivatives of $\mathcal{C}^L_{t+1}$ with respect to the four monetary assets and $\mathcal{C}^L_{xx,t}$ the corresponding Hessian. Here $\mathbf{e}_j$ is the unit vector associated with category $j$. The resulting system can be written as
\begin{equation}
    \begin{bmatrix}
        \upsilon_t\mathcal{C}^L_{xx,t} & \mathcal{C}^L_{x,t} \\
        (\mathcal{C}^L_{x,t})' & 0
    \end{bmatrix}
    \begin{bmatrix}
        \displaystyle\frac{\partial \mathbf{x}_{t+1}}{\partial p^j_t} \\[0.4cm]
        \displaystyle\frac{\partial \upsilon_t}{\partial p^j_t}
    \end{bmatrix}
    =
    \begin{bmatrix}
        \mathbf{e}_j \\
        0
    \end{bmatrix}.
    \label{compensateddemandsystem}
\end{equation}
The last row of the system holds the liquidity services required to support consumption fixed. Expenditure on liquidity services is allowed to adjust. The remaining rows account for substitution through all three CES nests. Consequently, a change in the user cost of savings deposits can affect stablecoin demand even though savings deposits do not directly provide payment services. In the economy without stablecoins, the stablecoin row and column are deleted from system (\ref{compensateddemandsystem}), and the sum below runs over $c$, $P$, and $T$.

For fixed liquidity-service parameters, conditional demands are proportional to consumption. Using the compensated responses defined in equation (\ref{compensateddemand}), the total differential of each monetary balance is
\[
    \mathrm{d}x_{k,t+1} =\sum_{j}t_{kj,t}\,\mathrm{d}p^j_t +\frac{x_{k,t+1}}{c_t}\,\mathrm{d}c_t.
\]
The first term captures substitution following changes in user costs, holding consumption purchases fixed. The second captures changes in the quantity of liquidity services required when consumption changes.

%%%%%%%%%%%%%%%%%%%%%% SC issuer
\subsection{Stablecoin issuers}\label{app:scissuer}
The stablecoin issuer maximizes the objective in equation (\ref{scportfolioobj}), taking issuance and its promised return as given, subject to its balance sheet, equation (\ref{scbs}), and the backing requirement, equation (\ref{db}). Let $\mu^s_t$ denote the multiplier on the balance sheet identity and $\xi^s_t$ the multiplier on the backing requirement. The Lagrangian is
\begin{align*}
    \mathcal{L}^s_t &= \mathbb{E}_t\left[\Lambda_{t,t+1}\frac{R^b_{t+1}b^s_{t+1}+R^P_{t+1}n^s_{t+1}-R^s_{t+1}s_{t+1}}{\pi_{t+1}}\right]-C^s_t \\
    &+\mu^s_t\left(s_{t+1}-b^s_{t+1}-n^s_{t+1}\right)+\xi^s_t\left(n^s_{t+1}-\lambda^s s_{t+1}\right).
\end{align*}
The first-order conditions with respect to government bonds and payment deposits are, respectively:
\begin{align}
     b^s_{t+1}: \qquad & \mathbb{E}_t\left[ \Lambda_{t,t+1}\frac{R^b_{t+1}}{\pi_{t+1}}\right]-\omega_s(1-\psi_s)\frac{C^s_t}{n^s_{t+1}+\omega_s b^s_{t+1}}-\mu^s_t=0, \label{optbs}\\
    n^s_{t+1}: \qquad & \mathbb{E}_t\left[ \Lambda_{t,t+1} \frac{R^P_{t+1}}{\pi_{t+1}} \right] -(1-\psi_s) \frac{C^s_t} {n^s_{t+1}+\omega_s b^s_{t+1}}-\mu^s_t+\xi^s_t=0.\label{optns}
\end{align}
The complementary slackness conditions are
\begin{align*}
    \xi^s_t \left(n^s_{t+1}-\lambda^s s_{t+1} \right)&=0,\\
    n^s_{t+1}-\lambda^s s_{t+1}&\geq0, \qquad \xi^s_t\geq0.
\end{align*}
Subtracting condition (\ref{optbs}) from condition (\ref{optns}) gives the backing-portfolio condition (\ref{scportfolio}). For the minimum deposit share to bind, the discounted return advantage of bonds over deposits must cover the additional operating-cost saving provided by deposits' greater redemption liquidity.

On the binding branch, equations (\ref{scbs}) and (\ref{db}) imply that backing assets increase proportionally with issuance. Substituting this backing mix into equation (\ref{scicost}) gives
\[
    C^s_t =\phi_s\left[\lambda^s+\omega_s(1-\lambda^s)\right]^{1-\psi_s}s_{t+1}.
\]
Hence total operating costs are linear in issuance on this branch. Let $V^{s,\mathrm{net}}_t$ denote the optimized discounted net payoff in equation (\ref{scportfolioobj}). Holding backing returns, the promised stablecoin return, household payoff valuation, and structural parameters fixed,
\[
    \frac{\partial V^{s,\mathrm{net}}_t}{\partial s_{t+1}} =P^N_t\left[(1-\lambda^s)R^b_{t+1} +\lambda^s R^P_{t+1}-R^s_{t+1}\right] -\frac{C^s_t}{s_{t+1}} =P^N_t\left(MV^s_t-R^s_{t+1}\right).
\]
Using $P^N_t=1/R^e_{t+1}$ yields equation (\ref{scmv}). This derivative measures the value of serving an additional unit of household demand. Under the unremunerated regime, the fixed return is $R^s_{t+1}=1$, giving the participation condition stated in Section \ref{scissuer}.
In the remunerated regime, each issuer $j$ chooses its return $R^s_{j,t+1}$ to maximize expected discounted profits, taking $MV^s_t$ as given:
\begin{equation}
    s_{j,t+1}\mathbb{E}_t\left[\frac{\Lambda_{t,t+1}}{\pi_{t+1}}\right]\left(MV^s_t-R^s_{j,t+1}\right). \label{scremobj}
\end{equation}
The first-order condition is
\begin{equation}
    R^s_{j,t+1}:\qquad -s_{j,t+1}+\left(MV^s_t-R^s_{j,t+1}\right)\frac{\partial s_{j,t+1}}{\partial R^s_{j,t+1}}=0. \label{optscr}
\end{equation}
Holding consumption purchases, household payoff valuation, the management charge, and competitors' rates fixed, differentiating $s_{j,t+1}=\sigma^s_{j,t}s_{t+1}$ gives
\begin{align*}
    \frac{1}{s_{j,t+1}} \frac{\partial s_{j,t+1}}{\partial R^s_{j,t+1}} &=\frac{\partial\log\sigma^s_{j,t}}{\partial R^s_{j,t+1}}+\frac{t_{ss,t}}{s_{t+1}}\frac{\partial p^s_t}{\partial R^s_{j,t+1}}\\
    &=\frac{\alpha_s(1-\sigma^s_{j,t}) -\sigma^s_{j,t}t_{ss,t}/s_{t+1}}{R^e_{t+1}}.
\end{align*}
The second equality uses equations (\ref{providershareelasticity}), (\ref{providerratecategorycost}), and (\ref{compensateddemand}). Substituting this response into equation (\ref{optscr}) and imposing symmetry across issuers gives equation (\ref{optrs}).

%%%%%%%%%%%%%%%%%%%%%% Banks
\subsection{Banks}\label{app:banks}

%%%%%%%%%%%
\subsubsection{Bank treasury}\label{app:banktreasury}
For the derivation, let $\mathcal{V}^b_t(q_tk_{t+1},r_{t+1},b^b_{t+1},N_t)$ denote the expected discounted payoff on the right-hand side of equation (\ref{bankvalue}), before optimizing the current
portfolio, with deposit funding determined by equation (\ref{bankbs}). Entrant endowments do not enter the incumbent banker's payoff. The settlement-cost technology is homogeneous of degree one in settlement traffic and liquid assets. In particular, for any $a>0$:
\begin{equation}
    C^b(aT^b_t,aH^b_t) = a\,C^b(T^b_t,H^b_t). \label{bankcosthomogeneity}
\end{equation}
Holding deposit composition and prices fixed, a proportional scaling of the bank's assets, deposits, and net worth scales the bank problem by the same factor. Thus, $\mathcal{V}^b_t$ is homogeneous of degree one in its four arguments. By Euler's theorem, any differentiable function that is homogeneous of degree one is equal to the sum of each argument multiplied by its marginal contribution:
\begin{equation}
    \mathcal{V}^b_t = q_t k_{t+1}\frac{\partial \mathcal{V}^b_t}{\partial (q_t k_{t+1})}+r_{t+1}\frac{\partial \mathcal{V}^b_t}{\partial r_{t+1}}+b^b_{t+1}\frac{\partial \mathcal{V}^b_t}{\partial b^b_{t+1}}+N_t\frac{\partial \mathcal{V}^b_t}{\partial N_t}. \label{bankvalueeuler}
\end{equation}
At the chosen portfolio, $\mathcal{V}^b_t=V_t(N_t)$. Since only productive assets enter the diversion payoff, the interior reserve and bond conditions imply $\partial\mathcal{V}^b_t/\partial r_{t+1} =\partial\mathcal{V}^b_t/\partial b^b_{t+1}=0$. The coefficients $\nu_t$ and $\eta_t$ denote the marginal values of productive assets and bank net worth, respectively:
\begin{equation*}
    \nu_t \equiv \frac{\partial \mathcal{V}^b_t}{\partial (q_t k_{t+1})}, \qquad \eta_t \equiv \frac{\partial \mathcal{V}^b_t}{\partial N_t}.
\end{equation*}
Evaluating these derivatives at the chosen portfolio and substituting into equation (\ref{bankvalueeuler}) gives equation (\ref{bankvaluelinear}).

Using the bank leverage $\phi_t$, defined in Section \ref{banktreasury}, next-period continuation value can be written as
\begin{equation}
    V_{t+1}(\mathcal{N}_{t+1}) = \left( \nu_{t+1}\phi_{t+1} + \eta_{t+1} \right) \mathcal{N}_{t+1}, \label{bankvaluecontinuation}
\end{equation}
Let $\ell_t$ denote the multiplier on the balance sheet identity and $\chi_t$ the multiplier on the incentive constraint. Using equation (\ref{bankvaluecontinuation}), the bank treasury's date-$t$ Lagrangian is
\begin{align*}
    \mathcal{L}^b_t &= (1+\chi_t)\mathbb{E}_t \bigg\{ \Lambda_{t,t+1} \left[1-\theta_{t+1} + \theta_{t+1}\left(\nu_{t+1}\phi_{t+1} + \eta_{t+1} \right) \right] \mathcal{N}_{t+1} \bigg\} \notag\\
    &-\chi_t \lambda_{\mathrm{div}} q_t k_{t+1}-\ell_t\left[q_t k_{t+1}+r_{t+1}+b^b_{t+1}+C^b_t-N_t-D_{t+1} \right].
\end{align*}
Using equation (\ref{proportionaldeposits}), the bank's first-order conditions with respect to capital, reserves, government bonds, and total deposits are, respectively:
\[
    \Omega_{t+1}=1-\theta_{t+1}+\theta_{t+1}
        (\nu_{t+1}\phi_{t+1}+\eta_{t+1}).
\]
\begin{align}
    k_{t+1}: \qquad & (1+\chi_t)\mathbb{E}_t\Big\{\Lambda_{t,t+1}\Omega_{t+1}
        \big[(1-\tau^K_{t+1})q_t R^k_{t+1}
          +(q_{t+1}-\delta)\xi^q_{t+1}\big]\Big\} \notag \\
    & -\ell_t q_t-\chi_t \lambda_{\mathrm{div}} q_t=0, \label{optkb} \\
    r_{t+1}: \qquad & (1+\chi_t)\mathbb{E}_t\Bigg\{ \Lambda_{t,t+1} \left[1-\theta_{t+1}+\theta_{t+1}\left(\nu_{t+1}\phi_{t+1}+\eta_{t+1}\right) \right] \frac{R^r_{t+1}}{\pi_{t+1}} \Bigg\} \notag\\
    &-\ell_t\left[1+(1-\varphi)\frac{C^b_t}{r_{t+1}+\omega_m b^b_{t+1}}\right]=0, \label{optr} \\
    b^b_{t+1}: \qquad & (1+\chi_t)\mathbb{E}_t\Bigg\{ \Lambda_{t,t+1}\left[ 1-\theta_{t+1}+\theta_{t+1}\left( \nu_{t+1}\phi_{t+1}+\eta_{t+1}\right) \right] \frac{R^b_{t+1}}{\pi_{t+1}}\Bigg\} \notag\\
    & -\ell_t\left[1+\omega_m(1-\varphi)\frac{C^b_t}{r_{t+1}+\omega_m b^b_{t+1}}\right]=0, \label{optbb} \\
    D_{t+1}: \qquad & -(1+\chi_t)\mathbb{E}_t\Bigg\{ \Lambda_{t,t+1} \left[ 1-\theta_{t+1}+\theta_{t+1}\left(\nu_{t+1}\phi_{t+1}+\eta_{t+1}\right) \right] \frac{R^F_{t+1}}{\pi_{t+1}} \Bigg\} \notag\\
    & +\ell_t\left[1-\varphi\frac{C^b_t}{D_{t+1}}\right]=0. \label{optd}
\end{align}
The feasibility and complementary slackness conditions are
\begin{align*}
    \chi_t\left[V_t(N_t) - \lambda_{\mathrm{div}} q_t k_{t+1} \right] &= 0, \\
    V_t(N_t)-\lambda_{\mathrm{div}} q_t k_{t+1} &\geq 0,\qquad\chi_t \geq 0,
\end{align*}
Solving the deposit-funding condition (\ref{optd}) for the balance-sheet multiplier gives
\begin{equation}
    \ell_t = \frac{(1+\chi_t)\mathbb{E}_t\left\{\Lambda_{t,t+1}\left[1-\theta_{t+1}+\theta_{t+1}\left(\nu_{t+1}\phi_{t+1}+\eta_{t+1}\right)\right]\dfrac{R^F_{t+1}}{\pi_{t+1}}\right\}}{1-\varphi C^b_t/D_{t+1}}.\label{bankell}
\end{equation}
Holding net worth, reserves, government bonds, prices, and deposit composition fixed, differentiating equation (\ref{bankbs}) and using equations (\ref{bankcost}) and (\ref{proportionaldeposits}) gives
\[
    \frac{\partial D_{t+1}}{\partial(q_tk_{t+1})} =\frac{1}{1-\varphi C^b_t/D_{t+1}}.
\]
Differentiating the conditional payoff $\mathcal V^b_t$ with respect to productive assets, accounting for this funding requirement, yields equation (\ref{banknu}). Substituting equation (\ref{bankell}) into the capital optimality condition (\ref{optkb}) and dividing by $q_t$ gives
\begin{equation}
    k_{t+1}: \qquad (1+\chi_t)\nu_t-\chi_t\lambda_{\mathrm{div}}=0. \label{optkb2}
\end{equation}
Substituting equation (\ref{bankell}) into the reserve and government-bond conditions (\ref{optr}) and (\ref{optbb}), and canceling the common valuation factor, yields equations (\ref{optr2}) and (\ref{optbb2}). Holding productive assets, reserves, government bonds, prices, and deposit composition fixed, differentiating equation (\ref{bankbs}) gives
\[
    \frac{\partial D_{t+1}}{\partial N_t} =-\frac{1}{1-\varphi C^b_t/D_{t+1}}.
\]
Differentiating $\mathcal V^b_t$ with respect to net worth, accounting for this reduction in deposit funding, yields equation (\ref{banketa}). Lastly, substituting equation (\ref{bankvaluelinear}) into
the binding incentive constraint (\ref{gkic}) gives
\[
    (\lambda_{\mathrm{div}}-\nu_t)q_tk_{t+1} =\eta_t N_t.
\]
Using the leverage definition in Section \ref{banktreasury} then yields equation (\ref{bankleverage}).

%%%%%%%%%%%
\subsubsection{Retail bank}\label{app:retailbank}
Hold the bank's asset positions, net worth, and prices fixed. Consider an additional unit of deposits that generates $\tau$ units of settlement traffic. It supplies one unit of funding but raises current settlement costs by $\tau\varphi C^b_t/T^b_t$. Allowing funding at the bank treasury's proportional margin, equation (\ref{proportionaldeposits}), to adjust, its marginal value in gross-rate units is
\[
    R^F_{t+1} \frac{1-\tau\varphi C^b_t/T^b_t} {1-\varphi C^b_t/D_{t+1}}.
\]
Setting $\tau=a_P$, $1$, and $0$ gives the marginal values of household payment deposits, issuer and firm payment deposits, and savings deposits in Section \ref{retailbank}, respectively. Using the average payment-funding value defined in Section \ref{retailbank}, together with total funding
(\ref{totbankdep}) and settlement traffic (\ref{banktraffic}), gives
\begin{align*}
    MV^P_t Q^P_{t+1}+MV^T_t Q^T_{t+1} &= \frac{R^F_{t+1}}{1-\varphi C^b_t/D_{t+1}} \left[D_{t+1}-\varphi C^b_t\right]\\
    &=R^F_{t+1}D_{t+1}.
\end{align*}
This establishes equation (\ref{retailfundingaggregation}).

Using equation (\ref{retailflexobj}), the retail bank's first-order conditions with respect to payment- and savings-deposit rates are, respectively:
\begin{align}
    R^P_{j,t+1}: \qquad & -D^P_{j,t+1}+(MV^h_t-R^P_{j,t+1})\frac{\partial D^P_{j,t+1}}{\partial R^P_{j,t+1}} -(n^s_{j,t+1}+n^f_{j,t+1}) \notag\\
    & + (MV^a_t-R^P_{j,t+1})\left(\frac{\partial n^s_{j,t+1}}{\partial R^P_{j,t+1}}+\frac{\partial n^f_{j,t+1}}{\partial R^P_{j,t+1}}\right) +(MV^T_t-R^T_{j,t+1})\frac{\partial D^T_{j,t+1}}{\partial R^P_{j,t+1}} = 0, \label{optRP} \\
    R^T_{j,t+1}: \qquad & (MV^h_t-R^P_{j,t+1}) \frac{\partial D^P_{j,t+1}}{\partial R^T_{j,t+1}} +(MV^a_t-R^P_{j,t+1})\left(\frac{\partial n^s_{j,t+1}}{\partial R^T_{j,t+1}}+\frac{\partial n^f_{j,t+1}}{\partial R^T_{j,t+1}}\right) \notag\\
    &-D^T_{j,t+1}+(MV^T_t-R^T_{j,t+1})\frac{\partial D^T_{j,t+1}}{\partial R^T_{j,t+1}} = 0. \label{optRT}
\end{align}
Using equations (\ref{providershareelasticity}), (\ref{providerratecategorycost}), and (\ref{compensateddemand}), together with the allocation assumptions in Section \ref{retailbank}, conditions (\ref{optRP}) and (\ref{optRT}) yield equations (\ref{flexpaymentrate}) and (\ref{flexsavingsrate}) in the symmetric equilibrium.

Each retail bank maximizes expected discounted deposit margins net of adjustment costs
\begin{align}
    \mathbb{E}_0 \sum_{t=0}^{\infty} \beta^t \frac{\lambda^{BC}_t}{\lambda^{BC}_0} \Bigg\{\mathbb{E}_t\left[\frac{\Lambda_{t,t+1}}{\pi_{t+1}}\right] \Big[ &(MV^h_t-R^P_{j,t+1})D^P_{j,t+1} +(MV^a_t-R^P_{j,t+1})(n^s_{j,t+1}+n^f_{j,t+1}) \notag\\
    &+(MV^T_t-R^T_{j,t+1})D^T_{j,t+1}
    \Big] -\mathcal A^P_{j,t}-\mathcal A^T_{j,t} \Bigg\}, \label{retaildynobj}
\end{align}
by choosing the sequence $\{X^P_{j,t+1},X^T_{j,t+1}\}_{t\geq0}$.
The bank's inherited balances are $Q^P_{j,t}=D^P_{j,t}+n^s_{j,t}+n^f_{j,t}$ and $Q^T_{j,t}=D^T_{j,t}$. For $x\in\{P,T\}$ its cost is $\mathcal A^x_{j,t}=\kappa_x Q^x_{j,t}(\Delta X^x_{j,t})^2/(2\bar S^x)$. The bank's first-order conditions with respect to the two bank-chosen rate components are
\begingroup\small
\begin{align}
    X^P_{j,t+1}: \qquad & \mathbb{E}_t \left[\frac{\Lambda_{t,t+1}}{\pi_{t+1}}\right] \Bigg[-D^P_{j,t+1}+(MV^h_t-R^P_{j,t+1})\frac{\partial D^P_{j,t+1}}{\partial X^P_{j,t+1}}-(n^s_{j,t+1}+n^f_{j,t+1}) \notag\\
    & \hspace{0.6cm} +(MV^a_t-R^P_{j,t+1}) \left(\frac{\partial n^s_{j,t+1}}{\partial X^P_{j,t+1}}+\frac{\partial n^f_{j,t+1}}{\partial X^P_{j,t+1}}\right)+(MV^T_t-R^T_{j,t+1})\frac{\partial D^T_{j,t+1}}{\partial X^P_{j,t+1}}\Bigg] \notag\\
    &-\frac{\partial\mathcal A^P_{j,t}}{\partial X^P_{j,t+1}}-\mathbb{E}_t \Bigg[\Lambda_{t,t+1} \left(\frac{\partial\mathcal A^P_{j,t+1}}{\partial X^P_{j,t+1}}+\frac{\partial\mathcal A^T_{j,t+1}}{\partial X^P_{j,t+1}}\right) \Bigg] = 0, \label{optdynRP} \\
    X^T_{j,t+1}: \qquad & \mathbb{E}_t \left[\frac{\Lambda_{t,t+1}}{\pi_{t+1}}\right] \Bigg[(MV^h_t-R^P_{j,t+1})\frac{\partial D^P_{j,t+1}}{\partial X^T_{j,t+1}} +(MV^a_t-R^P_{j,t+1})\left(\frac{\partial n^s_{j,t+1}}{\partial X^T_{j,t+1}}+\frac{\partial n^f_{j,t+1}}{\partial X^T_{j,t+1}}\right) \notag \\
    & \hspace{0.6cm} -D^T_{j,t+1} +(MV^T_t-R^T_{j,t+1})\frac{\partial D^T_{j,t+1}}{\partial X^T_{j,t+1}} \Bigg] \notag\\
    &-\frac{\partial\mathcal A^T_{j,t}}{\partial X^T_{j,t+1}}-\mathbb{E}_t \Bigg[\Lambda_{t,t+1}\left(\frac{\partial\mathcal A^P_{j,t+1}}{\partial X^T_{j,t+1}}+\frac{\partial\mathcal A^T_{j,t+1}}{\partial X^T_{j,t+1}} \right) \Bigg] = 0. \label{optdynRT}
\end{align}
\endgroup
From equations (\ref{dynRP}) and (\ref{dynRT}), a change in the bank-chosen component changes the corresponding deposit rate one for one. Thus, the derivatives of deposit balances with respect to $X^P_{j,t+1}$ and $X^T_{j,t+1}$ coincide with the corresponding rate derivatives used in the flexible-rate problem. Using conditions (\ref{providershareelasticity}) and (\ref{compensateddemand}), we can use the same demand derivatives as above.

Raising its payment rate also changes the balances on which the bank pays next period's payment adjustment cost. Under the allocation assumptions in Section~\ref{retailbank}, $Q^P_{j,t+1}=\sigma^P_{j,t}Q^P_{t+1}$, and firm deposits are fixed in aggregate. Hence
\[
\frac{\partial Q^P_{j,t+1}}{\partial X^P_{j,t+1}}
=\frac{\partial \sigma^P_{j,t}}{\partial X^P_{j,t+1}}\,Q^P_{t+1}
+\sigma^P_{j,t}\left(\frac{\partial D^P_{t+1}}{\partial X^P_{j,t+1}}+\frac{\partial n^s_{t+1}}{\partial X^P_{j,t+1}}\right).
\]
The first term captures the balances the bank attracts from other banks, from (\ref{providershareelasticity}). The second is the change in total payment funding: by (\ref{providerratecategorycost}) and (\ref{compensateddemand}), household payment deposits change by $-t_{PP,t}\sigma^P_{j,t}/R^e_{t+1}$ and issuer deposits by $-\lambda^s t_{sP,t}\sigma^P_{j,t}/R^e_{t+1}$. At symmetry,
\[
\frac{1}{\sigma^P_t}\frac{\partial Q^P_{j,t+1}}{\partial X^P_{j,t+1}}
=\frac{Q^P_{t+1}}{R^e_{t+1}}\left(A^P_t+B^h_{PP,t}+B^s_{PP,t}\right).
\]
The switching term $A^P_t$ would be missing if we differentiated aggregate balances. Applying the same calculation to savings and dividing the two conditions by the respective symmetric shares gives (\ref{dynamicpaymentrate}) and (\ref{dynamicsavingsrate}).

    \clearpage
    \section{Model parameters}\label{app:parameters}
    \begin{table}[!htbp]
    \centering
    \caption{Model parameters}
    \label{tab:parameters}
    \vskip 0.5em
    \resizebox{\textwidth}{!}{\begin{threeparttable}
    \renewcommand{\arraystretch}{0.90}
    \begin{tabular}{l*{3}{c}}
    \toprule \toprule
    \multicolumn{1}{c}{Parameter}&\multicolumn{1}{c}{Value}&\multicolumn{1}{c}{Source/Motivation}& \multicolumn{1}{c}{Description}\\
    \midrule
    \multicolumn{3}{l}{Households}\\
    $\beta$ & $0.995$ & Standard & Discount factor\\
    $\gamma$ & $1$ & Standard & Risk aversion\\
    $\phi_l$ & $1$ & Standard & Frisch elasticity\\
    $\varphi_l$ & $5.775$ & Calibrated & Labor disutility\\
    $\mu^C$, $\eta^C$ & $0.25$, $0.4$ & Calibrated, Assumption & Cash vs.\ digital money\\
    $\mu^D$, $\eta^D$ & $0.30730$, $6$ & Calibrated, Assumption & Deposits vs.\ stablecoins\\
    $\vartheta_s$ & $0.69270$ & $1-\mu^D$ & Stablecoin service weight\\
    $\mu^L$, $\eta^L$ & $0.92025$, $11.87$ & Calibrated & Payment liquidity vs.\ savings\\
    $a_P$, $a_T$ & $0.622$, $1.124$ & Deposit split and markdowns & Service units of deposits\\
    $\alpha_P$, $\alpha_T$ & $147.9$, $148.2$ & Deposit split and markdowns & Switching sensitivity, deposits\\
    $\alpha_s$ & $2226.5$ & Assumption & Switching sensitivity, stablecoins\\
    $\sigma^P$, $\sigma^T$, $\sigma^s$ & $0.2$, $0.2$, $0.5$ & Assumption & Symmetric provider shares\\
    $\tau^{cat}$ & $0.06$ & Assumption & Stablecoin management charge\\
    $\zeta$ & $0$ & Baseline & Resource share of the charge\\
    \midrule
    \multicolumn{3}{l}{Banks}\\
    $\phi_b$, $\varphi$ & $0.000135$, $2$ & Calibrated & Settlement costs\\
    $\omega_m$ & $0.45$ & Assumption & Settlement weight of bonds\\
    $\bar{\theta}$ & $0.972$ & \textcite{Gertler2011} & Banker survival rate\\
    $\lambda_{\mathrm{div}}$, $\omega_{\mathrm{entry}}$ & $0.36326$, $0.003628$ & Leverage $=4$, spread $=100$ bp & Financial contract\\
    $\kappa_P$, $\kappa_T$ & $161.4$, $0.600$ & Deposit-rate pass-through & Rate-adjustment costs\\
    $\iota_P$, $\iota_T$ & $0.15$, $0.9625$ & Deposit-rate pass-through & Benchmark links\\
    $\bar S^P$, $\bar S^T$ & $0.010742$, $0.006708$ & No stablecoins & Adjustment cost scales\\
    $\bar r$ & $0.23387$, $0.19164$ & Demand at $\bar R^r$ & Reserves: \textsc{None}, 1\% adoption\\
    \midrule
    \multicolumn{3}{l}{Stablecoin issuers}\\
    $\lambda^s$ & $0.6$ & MiCA-motivated & Minimum deposit-backing share\\
    $\omega_s$ & $0.45$ & Assumption & Liquidity weight of bonds\\
    $\phi_s$, $\psi_s$ & $0.00003$, $2$ & Assumption & Issuance costs\\
    \midrule
    \multicolumn{2}{l}{Firms}\\
    $\alpha$ & $0.33$ & Standard & Capital share of output\\
    $\delta$ & $0.025$ & Standard & Capital depreciation rate\\
    $\theta_p$ & $0.80$ & Standard & Probability of fixed price\\
    $\eta^p$ & $1/6$ & Standard & Inv.\ elast.\ of sub.\ between goods\\
    $\kappa_I$ & $2$ & Standard & Investment adjustment cost\\
    $\bar{I}$ & $0.12047$ & Fixed scale & Investment adjustment\\
    $\psi_w$ & $0.25$ & Assumption & Working-capital requirement\\
    $\bar{a}$ & $1$ & Standard & Productivity\\
    \midrule
    \multicolumn{3}{l}{Government}\\
    $\bar R^r$ & $1.00729$ & 2.91\% annual, common & Reserve rate\\
    $\bar{\pi}$ & $1.005$ & 2\% annual & Inflation target\\
    $\rho_r$, $\theta_\pi$, $\theta_y$ & $0.8$, $1.5$, $0.125$ & Standard & Reserve-rate rule\\
    $\mu_r$ & $0.5$ & Assumption & Persistence of reserve supply\\
    $\tilde d^g$ & $3.6$ & Reference: 90\% of annual GDP & Debt-to-output ratio\\
    $\chi^f$ & $0.87432$ & Calibrated & Other investors' share of bonds\\
    $g_0$ & $0.17589$ & Calibrated & Spending intercept\\
    $\tau_0^K$, $\tau_0^N$ & $0.30$, $0.27856$ & Assumption, budget balance & Tax intercepts\\
    $\rho_g$, $\rho_N$, $\rho_K$ & $0.9$ & Assumption & Persistence of fiscal rules\\
    $\phi_{gy}$, $\phi_{gb}$ & $0.1$, $0.1$ & Assumption & Spending rule\\
    $\phi_{Ny}$, $\phi_{Nb}$, $\phi_{Ky}$, $\phi_{Kb}$ & $0$, $0.05$, $0$, $0.05$ & Assumption & Tax rules\\
    \midrule
    \multicolumn{3}{l}{Shocks}\\
    $\rho_a$, $\rho_\xi$, $\rho_\theta$ & $0.9$, $0.66$, $0.5$ & Assumption & Persistence\\
    $\sigma_a,\sigma_g,\sigma_N,\sigma_K$ & $0.007,0.005,0.001,0.001$ & Assumption & Innovation standard deviations\\
    $\sigma_r,\sigma_\xi,\sigma_\theta$ & $0.001,0.005,0.010$ & Assumption & Innovation standard deviations\\
    $\rho_z$ & $0.8$ & Assumption & Persistence of payment needs\\
    \bottomrule
    \end{tabular}
\end{threeparttable}
}
    \vskip 0.5em
    \begin{minipage}{\textwidth}
    \footnotesize
    \textit{Note}: This table shows the baseline calibration. Rates are gross quarterly values unless stated otherwise.
    \end{minipage}
    \end{table}
\fi

\end{document}